\documentclass[a4paper,fleqn]{cas-dc}

\usepackage[numbers]{natbib}

\usepackage{subcaption}

\graphicspath{{image/},{image_simulation/}}

\newcommand{\bs}[1]{\boldsymbol{#1}} %ベクトル用の太字
\newcommand{\mr}[1]{\mathrm{#1}}

\begin{document}
\let\WriteBookmarks\relax
\def\floatpagepagefraction{1}
\def\textpagefraction{.001}
\shorttitle{Fault-Tolerant Control for Quadcopters Integrating Fault Diagnosis, DES Optimization, and NMPC}
\shortauthors{D. Muroki and T. Ohtsuka}

\title [mode = title]{Fault-Tolerant Control for Quadcopters Integrating Fault Diagnosis, Dynamic Equilibrium State Optimization, and Nonlinear Model Predictive Control}

\author[1]{Daisuke Muroki}[orcid=0009-0005-3898-9461]%
\cormark[1]
\ead{d-muroki@sys.i.kyoto-u.ac.jp}
\credit{Writing - original draft, Visualization, Validation, Software, Methodology, Investigation, Formal analysis, Conceptualization}

\author[1]{Toshiyuki Ohtsuka}[orcid=0000-0003-3554-8933]%
\cormark[1]
\ead{ohtsuka@i.kyoto-u.ac.jp}
\credit{Writing - review \& editing, Supervision, Resources, Methodology, Funding acquisition, Conceptualization}

\affiliation[1]{organization={Graduate School of Informatics, Kyoto University},
            addressline={36-1 Yoshida-Honmachi, Sakyo-ku},
            city={Kyoto},
            postcode={606-8501},
            country={Japan}}

\cortext[1]{Corresponding authors}

\begin{abstract}
  This study proposes an active fault-tolerant control strategy for quadcopters that integrates fault diagnosis, online dynamic equilibrium state (DES) optimization, and nonlinear model predictive control (NMPC).
  First, we propose a fault diagnosis method that estimates the effectiveness of each rotor online using exponentially weighted least squares (EWLS) based on body-frame specific force and angular acceleration obtained from an inertial measurement unit (IMU) and the modeled thrust computed from commanded thrusts. No additional sensors are required specifically for fault diagnosis.
  Second, we formulate an optimization problem for the DES. The feasibility of maintaining a constant altitude under a fault condition is determined by solving this problem.
  This optimization updates the state and input references for NMPC online, while minimizing the yaw angular velocity and satisfying the physical constraints.
  This integrated approach uses fixed controller weights independent of the fault condition and enables a single controller to handle various rotor faults, including severe partial losses of effectiveness and simultaneous multiple-rotor faults. Furthermore, the controller explicitly accounts for angular velocity constraints, improving its applicability to real quadcopters.
  The effectiveness of the proposed strategy is verified through both numerical simulations and hardware experiments. Simulations identify the operational bounds for various fault conditions and demonstrate that stable flight can be achieved while satisfying constraints even after a severe rotor fault.
  Hardware experiments further demonstrate that position tracking can be maintained while minimizing the yaw angular velocity even under a severe fault involving partial losses of effectiveness in all four rotors.
\end{abstract}


% \nonumnote{A preliminary version of this paper was presented at the 2026 IEEE/SICE International Symposium on System Integration~\cite{Muroki2026SII}.}

\maketitle

\section{Introduction}
% This section outlines the research motivation, reviews related work, and details the primary contributions of this study.

\subsection{Motivation}
In recent years, unmanned aerial vehicles (UAVs), particularly multicopters, have been widely used in applications such as agriculture, logistics, and infrastructure inspection~\cite{GarciaCarrillo2013}.
However, faults in their propulsion systems, such as motor degradation and propeller damage, can lead to loss of control and crashes. Although quadcopters are widely used, they have only four rotors and lack inherent redundancy, making them vulnerable to propulsion system faults.
Therefore, it is essential to implement fault-tolerant control (FTC) techniques to handle such faults. This study develops an active FTC method for quadcopters that is capable of handling various rotor faults, including severe partial losses of effectiveness and simultaneous multiple-rotor faults.

\subsection{Related Work}
FTC for multirotor UAVs is generally classified as either passive
fault-tolerant control (PFTC) or active fault-tolerant control (AFTC).
PFTC compensates for the effects of faults without explicitly estimating the fault condition~\cite{li2013passive,Xu2016IJIUS,Ke2023TRO,Beyer2023JGCD,Chen2025IROS}.
In contrast, AFTC uses fault information obtained by fault detection and diagnosis (FDD) to reconfigure the controller or update the model used for control~\cite{Shu2018JACIII,jung2021fault,yeom2024experimental,Yang2026RAL}.
In a quadcopter, severe faults can prevent it from maintaining hover, making it impossible to perform simultaneous four-degree-of-freedom control of collective thrust, roll, pitch, and yaw. Thus, to maintain flight under severe rotor faults, control strategies that allow yaw rotation about the vertical axis have been widely studied~\cite{freddi2011feedback,Lanzon2014JGCD,Mueller2016IJRR}.

Studies that have demonstrated FTC on real hardware under known fault conditions, without explicitly addressing FDD,
include~\cite{Mueller2016IJRR,Sun2020TRO,nan2022nonlinear}.
For the complete fault of one or two opposing rotors, Mueller et al. demonstrated FTC based on a relaxed hover solution~\cite{Mueller2016IJRR}. Sun et al. showed that flight could be maintained even under wind disturbances using incremental nonlinear dynamic inversion (INDI)~\cite{Sun2020TRO}.
Nan et al. proposed an FTC approach using nonlinear model predictive control (NMPC) that directly handles the nonlinear dynamics and input constraints under fault conditions, and showed that recovery from aggressive trajectories is possible even after the complete fault of a single rotor~\cite{nan2022nonlinear}.

As a PFTC approach capable of handling severe faults without explicit FDD, a robust control method that compensates for rotor faults as disturbances was proposed by Ke et al.~\cite{Ke2023TRO}. Through outdoor experiments, they demonstrated that their proposed controller could handle sequential faults involving up to three rotors, consisting of partial losses of effectiveness and at most two complete rotor faults.

Recent hardware-validated examples of AFTC integrating FDD with
FTC include~\cite{yeom2024experimental,Yang2026RAL}.
Yeom et al.~\cite{yeom2024experimental} developed an AFTC system that integrates $\mathcal{L}_1$ adaptation-based FDD and switches to a geometric controller without yaw control when the estimated rotor effectiveness drops below 50\%.
They validated this approach in hardware experiments for the complete fault of one or two opposing rotors.
Yang et al.~\cite{Yang2026RAL} proposed a multiple model $\mathcal{L}_1$ adaptive controller that identifies the faulty rotor by matching uncertainty estimates to predetermined complete-fault patterns, and switches to the corresponding controller. They demonstrated continued flight in hardware experiments with wind disturbances and an additional payload.

However, these prior studies have the following limitations.
First, most methods validated on real hardware were designed for predetermined fault conditions or required controller reconfiguration according to a diagnosed fault pattern.
Consequently, a unified approach using a single nonlinear controller has not been sufficiently validated on real hardware to handle diverse fault conditions, ranging from minor effectiveness loss to simultaneous multiple-rotor faults. Furthermore, an online method has not been developed to determine the existence of an equilibrium state for maintaining altitude under thrust constraints for given values of rotor effectiveness.

Second, control methods designed for severe faults often abandon yaw angle control and therefore cannot track the desired yaw angle even when sufficient thrust margin remains during minor faults.
This can disrupt missions that rely on heading-dependent sensors, such as cameras and LiDAR.

Finally, sacrificing yaw control during severe faults can result in excessive yaw angular velocity.
This rapid rotation causes gyroscope saturation, degraded camera-based state estimation, and vibrations induced by small airframe asymmetries~\cite{Ke2023TRO,yeom2024experimental,Sun2021RAL}.
While Yeom et al.~\cite{yeom2024experimental} demonstrated a mechanical approach of adding rotational drag to constrain post-fault yaw angular velocity, control-based methods for actively reducing angular velocity have not been sufficiently developed.

In our previous studies~\cite{Muroki2025FaultTolerantControl, Muroki2026SII}, fault-tolerant control methods were developed by integrating online fault diagnosis with NMPC to handle diverse rotor faults with a single controller.
However, the previous fault diagnosis method caused large estimation errors during rapid input transients.
In~\cite{Muroki2026SII}, the dynamic equilibrium state was introduced to evaluate fault conditions and avoid gyroscope saturation.
However, it was computed offline over a discrete grid, which makes it difficult to handle simultaneous faults of three or more rotors.
Finally, both previous studies validated the control methods only through numerical simulations, without performing flight experiments using a physical quadcopter.

\subsection{Contributions}
To address these issues, this study proposes a new FTC framework that integrates fault diagnosis, dynamic equilibrium state (DES) optimization, and NMPC.
Figure~\ref{fig:system} shows a block diagram of the overall system configuration.
The main contributions of this paper are summarized as follows:
%%%%%%%%%%%%%%%%%%%%%%%%%%%%%%%%%%
%%%システム構成図
\begin{figure}[pos=tb]
  \centering
  \includegraphics[width=\linewidth]{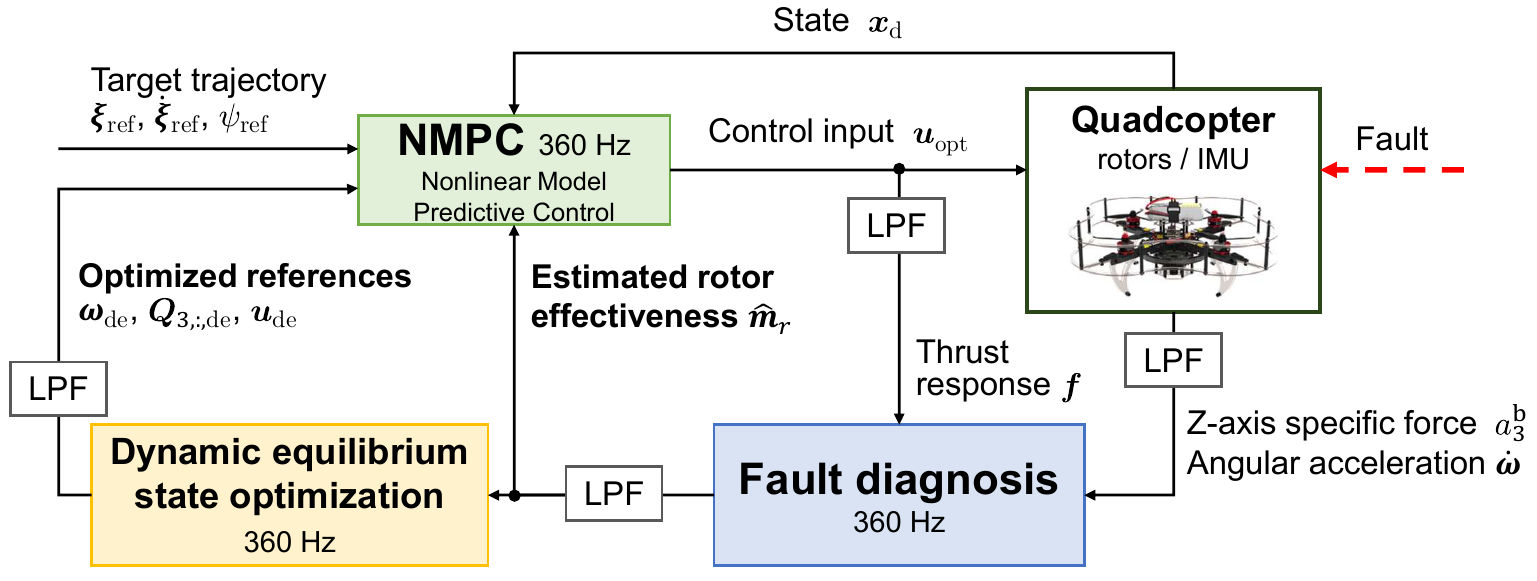}
  \caption{Architecture of the proposed FTC system. The system integrates fault diagnosis and DES optimization with NMPC. LPF denotes a low-pass filter used to process noisy sensor measurements.
    Note that $360\,\mathrm{Hz}$ corresponds to the rate used in the subsequent simulations and experiments.}
  \label{fig:system}
\end{figure}
%%%%%%%%%%%%%%%%%%%%%%%%%%%%%%%%%%

First, we propose a fault diagnosis method that estimates the effectiveness of each rotor online using exponentially weighted least squares (EWLS).
The effectiveness is defined as the ratio of the actual thrust to the modeled thrust.
This method calculates the estimates directly based on body-frame specific force and angular acceleration obtained from an inertial measurement unit (IMU) and the modeled thrust computed from commanded thrusts. No additional sensors are required specifically for fault diagnosis.
Compared to the estimation method used in previous studies~\cite{Muroki2025FaultTolerantControl, Muroki2026SII}, the direct EWLS formulation improves estimation accuracy during rapid input transients.
By incorporating the estimated rotor effectiveness into the prediction model of NMPC, the proposed method directly accounts for nonlinear dynamics and input constraints without controller switching or model linearization, and effectively handles diverse faults, including partial losses of effectiveness, complete rotor faults, and simultaneous faults affecting multiple rotors.
Furthermore, provided that the control input is positive, the proposed fault diagnosis method is independent of the underlying control strategy. Therefore, it can be applied not only to model predictive control (MPC) but also to other control methods, such as proportional-integral-derivative (PID) controllers and linear quadratic regulators (LQRs).

Second, we introduce the DES, where a quadcopter maintains altitude while allowing yaw rotation, and formulate an optimization problem minimizing the magnitude of the yaw angular velocity subject to the DES conditions and thrust constraints.
This formulation serves two purposes.
The first is to evaluate the feasibility of maintaining flight for any fault pattern based on the existence of a DES.
This analysis can contribute to accident prevention by enabling the quadcopter to identify unrecoverable situations with no feasible DES, and by providing a trigger for motor shutdown or emergency landing control.
The second is to compute the optimal DES online at
each control cycle and use it as a dynamic reference for NMPC.
This eliminates the need for fault-dependent weight adjustments and provides optimal references minimizing the yaw angular velocity.
Unlike the offline grid precomputation used in~\cite{Muroki2026SII}, the proposed method uses the horizontal dynamic equilibrium state~\cite{ooki2026horizontal} as the initial guess.
This formulation enables fast convergence and online computation without precomputation.
Under fault-free or minor fault conditions, the proposed method maintains yaw tracking of the desired yaw angle by incorporating a yaw attitude penalty term into the cost function of NMPC, without sacrificing yaw angle control. For severe faults, while the optimal DES references minimize the yaw angular velocity, a soft angular velocity penalty term is additionally incorporated into the cost function to penalize violations of angular velocity constraints and prevent gyroscope saturation.

Finally, the proposed control framework is validated through numerical simulations and indoor flight experiments across multiple flight trials.
The experimental results demonstrate that the proposed method maintains position tracking while satisfying angular velocity constraints under fault scenarios involving all four rotors, including a scenario in which thrust and moment balance requires continuous yaw rotation.

\subsection{Organization of the Paper}
The remainder of this paper is organized as follows.
Section~\ref{sec:modeling} describes the state equation of a quadcopter, including rotational aerodynamic drag and the first-order lag of rotor dynamics. Section~\ref{sec:control_system} details the proposed control system, including fault diagnosis, DES optimization, and an FTC method that integrates these components with NMPC.
Section~\ref{sec:simulation_experiments} numerically evaluates the range of fault conditions for which a DES exists and validates the control performance through numerical simulations and hardware experiments.
Finally, Section~\ref{sec:conclusion} concludes this paper and discusses future work.

%%%%%%%%%%%%%%%%%%%%%%%%%%%%%%%%%%%%%%%%%%%%%%%%%%%%%%%%%%%%%%%%%%%%%%%%%%%%%%%%
\section{Quadcopter Modeling} \label{sec:modeling}

% 単位クォータニオンとして説明する
This section presents the dynamic model of a quadcopter. Quaternions~\cite{Choset2005PrinciplesRobotMotion} are used to represent the quadcopter's attitude to avoid the gimbal lock problem associated with Euler angles. A quaternion and its conjugate are expressed as the vectors
\begin{equation}
  \boldsymbol{q}= \begin{pmatrix}q_0 \!&q_1 \!&q_2 \!&q_3\end{pmatrix}^\top,\enspace \boldsymbol{q}^{\dagger}= \begin{pmatrix}q_0 \!&-q_1 \!&-q_2 \!&-q_3\end{pmatrix}^\top,
  \label{eq:quaternion_vec}
\end{equation}
where $\boldsymbol{q}$ is a unit quaternion satisfying the constraint $\|\boldsymbol{q}\| = 1$.
%%%%%%%%%%クワッドコプタの概略図%%%%%%%%%
\begin{figure}[pos=bt]
  \centering
  \includegraphics[width=0.9\linewidth]{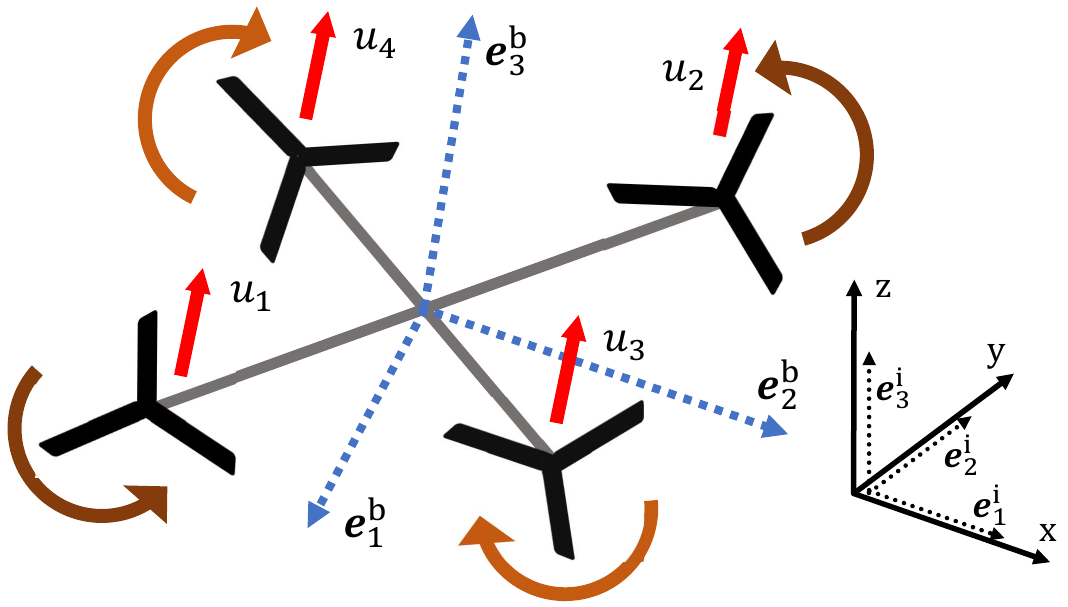}
  % \caption{クワッドコプタの概略図と座標系}
  \caption{Quadcopter schematic and coordinate system.}
  \label{fig:quadrocopter}
  % \vspace{-1mm}
\end{figure}
%%%%%%%%%%%%%%%%%%%%%%%%%%%%%%%%%%%%%%%

Next, as shown in Fig.~\ref{fig:quadrocopter}, the rotors are numbered from 1 to 4.  We define two coordinate systems: an inertial frame with basis vectors $\{\bs{e}^\mr{i}_1, \bs{e}^\mr{i}_2, \bs{e}^\mr{i}_3 \}$ and a body frame with basis vectors $\{\bs{e}^\mr{b}_1, \bs{e}^\mr{b}_2, \bs{e}^\mr{b}_3 \}$. The origin of the body frame is located at the quadcopter's center of mass, and its position in the inertial frame is denoted by $\boldsymbol{\xi}=\bigl( \begin{matrix} x \!& y \!& z \end{matrix} \bigr)^\top \in \mathbb{R}^{3}$. The angular velocity vector expressed in the body frame is denoted by $\boldsymbol{\omega}=\bigl( \begin{matrix}\omega_1 \! & \omega_2 \!& \omega_3\end{matrix} \bigr)^\top \in \mathbb{R}^{3}$. Let the state vector of the quadcopter be $\boldsymbol{x}_\mr{d}=\Bigl( \begin{matrix}
      \boldsymbol{\xi}^\top \!& \dot{\boldsymbol{\xi}}^\top \!& \boldsymbol{\omega}^\top \!& \boldsymbol{q}^\top \!& \boldsymbol{f}^\top \end{matrix} \Bigr)^\top \in \mathbb{R}^{17}$, where $\boldsymbol{f} = \bigl( \begin{matrix} f_1 \!& f_2 \!& f_3 \!& f_4 \end{matrix} \bigr)^\top$ is the modeled rotor-thrust response vector, and the control input vector be $\boldsymbol{u} = \bigl( \begin{matrix} u_1 \!& u_2 \!& u_3 \!& u_4 \end{matrix} \bigr)^\top$.
To model the dynamic response of the actuator, which was neglected in previous studies~\cite{Muroki2025FaultTolerantControl, Muroki2026SII}, a first-order lag model is introduced for the rotor thrust based on~\cite{nan2022nonlinear}:
\begin{equation}
  \dot{f}_i = \frac{1}{\sigma} (u_i - f_i) \quad (i=1,\dots,4),
  \label{eq:thrust_lag}
\end{equation}
where $\sigma$ is the time constant.
Assuming structural symmetry, the inertia matrix is diagonal, $\bs{J} = \operatorname{diag}(J_{xx}, J_{yy}, J_{zz}) \in \mathbb{R}^{3 \times 3}$, where $J_{xx}$, $J_{yy}$, and $J_{zz}$ are the principal moments of inertia. Then, using the quadcopter mass $m$ and the inertia matrix $\bs{J}$, the state equation of the quadcopter incorporating rotational aerodynamic drag and the thrust lag is expressed as
%%%%%%%%%%%%状態方程式%%%%%%%%%%%
\begin{equation}
  \dot{\boldsymbol{x}}_\mr{d}=\left(\begin{array}{c}{{\dot{\boldsymbol{\xi}}}}                                                                                          \\
      {{\frac{1}{m} \bs{Q} \bs{F}^\mr{b}-g \bs{e}_{3}^\mr{i}}}                                                               \\
      \bs{J}^{-1}(\bs{T} \boldsymbol{f} - \boldsymbol{\omega} \times \bs{J} \boldsymbol{\omega} -\bs{D} \boldsymbol{\omega}) \\
      {{\frac{1}{2} \bs{\Omega} \boldsymbol{q}}}                                                                             \\
      \frac{1}{\sigma}(\boldsymbol{u} - \boldsymbol{f})\end{array}\right),
  \label{eq:state}
\end{equation}
%%%%%%%%%%%%%%%%%%%%%%%%%%%%%%%%
where $\bs{Q}$ is the body-to-inertial rotation matrix, $\boldsymbol{F}^\mr{b} = \Bigl( \begin{matrix}
      0 \! & 0 \! & \sum\limits_{i=1}^4 f_i
    \end{matrix} \Bigr)^\top$ is the thrust vector expressed in the body frame, $g$ is the gravitational acceleration, and $\bs{\Omega}$ is the skew-symmetric matrix related to the time derivative of the quaternion. The term $\bs{D}\boldsymbol{\omega}$ represents rotational aerodynamic drag. This effect is non-negligible at large angular velocities and is modeled based on~\cite{Kai2017}. $\bs{D} \in \mathbb{R}^{3 \times 3}$ is a diagonal matrix, in which the diagonal elements are the drag coefficients $d_{1}$, $d_{2}$, and $d_{3}$.
Furthermore, $\bs{T}$ is expressed as
\begin{equation}
  \bs{T}=
  \begin{pmatrix}
    r_{1,y}   & r_{2,y}  & r_{3,y}  & r_{4,y}  \\
    -r_{1,x}  & -r_{2,x} & -r_{3,x} & -r_{4,x} \\
    -\kappa   & -\kappa  & \kappa   & \kappa
  \end{pmatrix},
\end{equation}
using the $x$ and $y$ components of the $i$-th rotor's coordinates, $r_{i,x}, \ r_{i,y}$, and a constant $\kappa$ representing the relationship between the rotor thrust and reaction torque.

%%%%%%%%%%%%%%%%%%%%%%%%%%%%%%%%%%%%%%%%%%%%%%%%%%%%%%%%%%%%%%%%%%%%%%%%%%%%%%%%
\section{Control System Design} \label{sec:control_system}
\subsection{Control System Architecture}
% In this study, the control of the quadcopter's position, velocity, attitude, and angular velocity is formulated as an optimal control problem.
As illustrated in Fig.~\ref{fig:system}, the overall control framework integrates fault diagnosis and DES optimization with NMPC.
To handle the nonlinear model and constraints of the quadcopter directly and control its position, velocity, attitude, and angular velocity, we employ NMPC.
In the proposed configuration, position and yaw-angle references are provided to NMPC from outside the controller.
Fault diagnosis estimates the rotor effectiveness from the body-frame specific force, the angular acceleration, and the first-order thrust response computed from the NMPC input.
DES optimization uses the estimated rotor effectiveness to compute references for angular velocity, attitude, and control input.
NMPC incorporates these references into the cost function and the estimated rotor effectiveness into the prediction model at each control cycle, allowing the same controller to handle various faults.
% This section briefly summarizes NMPC, a fault diagnosis method, online DES optimization under faults, and their integration into the proposed FTC method.

\subsection{Formulation of Nonlinear Model Predictive Control}
This section briefly summarizes NMPC.
NMPC is applicable to a nonlinear system described by the following state equation:
\begin{equation}
  \dot{\bs{x}}(t) = f \big(\bs{x}(t), \bs{u}(t), \bs{p}(t)\big),
\end{equation}
where $\bs{x}(t)$ is the state vector, $\bs{u}(t)$ is the control input vector, and $\bs{p}(t)$ is the time-varying parameter vector.
In NMPC, the control input profile $\bs{u}(\tau)$ is computed to minimize the cost function $\mathcal{J}$ over a finite prediction horizon $[t, t+T_p]$ with the initial state given by the current state $\bs{x}(t)$:
\begin{equation}
  \mathcal{J} = \varphi \big(\bs{x}(t+T_p), \bs{p}(t+T_p)\big) + \int_{t}^{t+T_p} L \big(\bs{x}(\tau), \bs{u}(\tau), \bs{p}(\tau)\big) d\tau,
  \label{eq:performance_index}
\end{equation}
where $\varphi$ is the terminal cost and $L$ is the stage cost. This optimization yields the optimal control function $\bs{u}_{\mr{opt}}(\tau; \bs{x}(t))$ $(t \le \tau \le t+T_p)$. In NMPC, only the initial value of the optimal control input $\bs{u}(t) = \bs{u}_{\mr{opt}}(t; \bs{x}(t))$ is applied to the system, and the optimal control problem is solved at each control cycle to achieve feedback control.

One advantage of NMPC is its ability to explicitly handle input constraints. Each rotor thrust input $u_i$ of the quadcopter is subject to the inequality constraint $u_{\min} \le u_i \le u_{\max}$, where $u_{\min}$ and $u_{\max}$ are the minimum and maximum rotor thrusts, respectively.
The dummy inputs $u'_i$ $(i = 1, \ldots, 4)$ are subsequently introduced to transform this inequality into the following equality constraint:
\begin{equation}
  \begin{aligned}
  C_i(u_i, u'_i) &:= \left( u_i - \frac{u_{\min} + u_{\max}}{2} \right)^2 + {u'_i}^2 \\
  &\quad - \left( \frac{u_{\max} - u_{\min}}{2} \right)^2 = 0.
  \end{aligned}
  \label{eq:dummy_input}
\end{equation}
The system dynamics function $f$, cost functions $\varphi$ and $L$, and constraint functions $C_i$ are assumed to be continuously differentiable.
In this study, the C/GMRES method~\cite{Ohtsuka2004,Ohtsuka2011} is used as a fast numerical solver to implement NMPC online.

\subsection{Fault Diagnosis} \label{sec:fault_diagnosis}
This section presents a method for diagnosing faults in a quadcopter using exponentially weighted least squares (EWLS)~\cite{Haykin1996}.
To represent the effectiveness of each rotor as a continuous value, we first introduce a parameter vector $\boldsymbol{m}_\mr{r}=\bigl( \begin{matrix}m_{\mr{r}1} \!& m_{\mr{r}2} \!& m_{\mr{r}3} \!& m_{\mr{r}4}\end{matrix} \bigr)^\top$. The true value of this effectiveness is defined at each control cycle as the ratio of the actual thrust under fault conditions to the modeled thrust:
\begin{equation}
  m_{\mr{r}i}(t)= \frac{f_{\mr{real},i}(t)}{f_i(t)}\ \ \ \ (i=1, \dots, 4),
  \label{eq:fault_diagnosis}
\end{equation}
where $f_{\mr{real},i}(t)$ is the actual thrust generated by the $i$-th rotor under fault conditions, and $f_i(t)$ is the thrust response modeled as a first-order lag in \eqref{eq:thrust_lag}.
This method utilizes the physical constraint that the motors of a multicopter cannot be reversed, i.e., the rotors cannot output negative thrust. The NMPC constraints ensure $u_{\mr{opt},i} \ge u_{\min} > 0$, which consequently keeps the thrust response $f_i > 0$.
This guarantees that the denominator in \eqref{eq:fault_diagnosis} never becomes zero, allowing $m_{\mr{r}i}$ to be well-defined as a ratio.

Let $\hat{m}_{\mr{r}i}$ denote the estimate of $m_{\mr{r}i}$.
In this method, $\hat{m}_{\mr{r}i} = 1$, $0 < \hat{m}_{\mr{r}i} < 1$, and $\hat{m}_{\mr{r}i} = 0$ correspond to the healthy state, a partial loss of effectiveness, and a complete fault, respectively.
If $\hat{m}_{\mr{r}i}$ exceeds 1, it indicates an abnormal condition in which, for example, a motor or circuit malfunction causes a larger thrust to be generated than commanded.
This formulation can potentially capture not only physical rotor faults but also uncertainty in payload mass, center-of-mass variations, and environmental disturbances such as vertical wind. Specifically, uncertainty in payload mass and vertical wind affect the total thrust, while center-of-mass variations change the roll and pitch moments generated by the rotors. By absorbing their combined effects into the estimated rotor effectiveness, this formulation enhances the robustness of the model-based control presented in Section~\ref{sec:nmpc_prediction}.

Let $\boldsymbol{a}^{\mr{b}}=\begin{pmatrix} a_1^{\mr{b}} &  a_2^{\mr{b}} & a_3^{\mr{b}}\end{pmatrix}^{\top} \in \mathbb{R}^{3}$ denote the specific force expressed in the body frame as measured by an onboard IMU.
Under the thrust model in \eqref{eq:state}, all rotor thrusts act along the third body axis.
Assuming the IMU is located at the center of mass, the third component of the body-frame specific force under the true rotor effectiveness is expressed as
\begin{equation}
  a_3^{\mr{b}}
  =
  \frac{1}{m}
  \sum_{i=1}^{4}
  m_{\mr{r}i}f_i.
  \label{eq:body_acceleration_thrust_axis}
\end{equation}

Using \eqref{eq:body_acceleration_thrust_axis} and the rotational
dynamics in \eqref{eq:state}, the following linear relationship is
obtained:
\begin{equation}
  \boldsymbol{y}_k
  =
  \boldsymbol{A} \mathrm{diag}(\boldsymbol{f}_k) \boldsymbol{m}_\mr{r}
  +
  \boldsymbol{b}_k,
  \label{eq:body_frame_observation}
\end{equation}
where $k$ is the discrete-time index, and $\boldsymbol{y}_k = {\setlength{\arraycolsep}{4.5pt}\begin{pmatrix} a_{3,k}^{\mr{b}} & \dot{\boldsymbol{\omega}}_k^{\top} \end{pmatrix}}^{\top} \in \mathbb{R}^4$ represents the observation vector consisting of the body-frame specific force along the third body axis and the body-frame angular acceleration.
The matrix $\boldsymbol{A}$ and the vector $\boldsymbol{b}_k$ in \eqref{eq:body_frame_observation} are defined as
\begin{equation}
  \boldsymbol{A}
  =
  {\setlength{\arraycolsep}{2.5pt}
  \begin{pmatrix}
    1/m                  & 1/m                  & 1/m                 & 1/m                  \\
    r_{1,y}/J_{xx}       & r_{2,y}/J_{xx}       & r_{3,y}/J_{xx}      & r_{4,y}/J_{xx}       \\
    -r_{1,x}/J_{yy}      & -r_{2,x}/J_{yy}      & -r_{3,x}/J_{yy}     & -r_{4,x}/J_{yy}      \\
    -\kappa/J_{zz}       & -\kappa/J_{zz}       & \kappa/J_{zz}       & \kappa/J_{zz}
  \end{pmatrix}}
  \in \mathbb{R}^{4\times4},
  \label{eq:body_frame_matrix_A}
\end{equation}
and
\begin{equation}
  \boldsymbol{b}_k
  =
  \begin{pmatrix}
    0 \\
    -\boldsymbol{J}^{-1}
    \left(
      \boldsymbol{D}\boldsymbol{\omega}_k
      +
      \boldsymbol{\omega}_k
      \times
      \boldsymbol{J}\boldsymbol{\omega}_k
    \right)
  \end{pmatrix}
  \in \mathbb{R}^{4}.
  \label{eq:body_frame_offset}
\end{equation}
By defining the regressor matrix and the shifted observation vector as
\begin{equation}
  \boldsymbol{H}_k
  =
  \boldsymbol{A} \mathrm{diag}(\boldsymbol{f}_k),
  \qquad
  \boldsymbol{z}_k
  =
  \boldsymbol{y}_k-\boldsymbol{b}_k,
  \label{eq:body_frame_regressor_shifted}
\end{equation}
the linear observation model is obtained as
\begin{equation}
  \boldsymbol{z}_k
  =
  \boldsymbol{H}_k \boldsymbol{m}_\mr{r}.
  \label{eq:body_frame_linear_observation}
\end{equation}

The rotor effectiveness vector $\boldsymbol{m}_\mr{r}$ is recursively estimated using the EWLS method. To prevent unrealistic estimates due to sensor noise, the estimate is regularized toward the nominal rotor effectiveness vector
\begin{equation}
  \boldsymbol{m}_{\rm r,nom}
  =
  \begin{pmatrix}
    1 & 1 & 1 & 1
  \end{pmatrix}^{\top}.
\end{equation}
The regularized EWLS problem is formulated as
\begin{equation}
  \hat{\boldsymbol{m}}_{\mathrm{r},k}
  =
  \arg\min_{\boldsymbol{m}_\mr{r}}
  \sum_{j=1}^{k}
  \lambda^{k-j}
  \left\|
  \boldsymbol{z}_j
  -
  \boldsymbol{H}_j \boldsymbol{m}_\mr{r}
  \right\|_2^2
  +
  \epsilon
  \left\|
  \boldsymbol{m}_\mr{r}
  -
  \boldsymbol{m}_{\rm r,nom}
  \right\|_2^2,
  \label{eq:ewls_problem}
\end{equation}
where $\lambda \in (0,1]$ is the forgetting factor and $\epsilon>0$ is the regularization parameter.
To solve this optimization problem, we define the exponentially weighted information matrix $\boldsymbol{S}_k \in \mathbb{R}^{4\times 4}$ and information vector $\boldsymbol{g}_k \in \mathbb{R}^4$ as
\begin{align}
  \boldsymbol{S}_k
   & =
  \sum_{j=1}^{k}
  \lambda^{k-j}
  \boldsymbol{H}_j^{\top}
  \boldsymbol{H}_j,
  \\
  \boldsymbol{g}_k
   & =
  \sum_{j=1}^{k}
  \lambda^{k-j}
  \boldsymbol{H}_j^{\top}
  \boldsymbol{z}_j.
\end{align}
For online implementation, these quantities are updated recursively as
\begin{align}
  \boldsymbol{S}_k
   & =
  \lambda \boldsymbol{S}_{k-1}
  +
  \boldsymbol{H}_k^{\top}
  \boldsymbol{H}_k,
  \\
  \boldsymbol{g}_k
   & =
  \lambda \boldsymbol{g}_{k-1}
  +
  \boldsymbol{H}_k^{\top}
  \boldsymbol{z}_k.
\end{align}
The estimate at each step is then given by
\begin{equation}
  \hat{\boldsymbol{m}}_{\mathrm{r},k}
  =
  \left(
  \boldsymbol{S}_k
  +
  \epsilon \boldsymbol{I}_4
  \right)^{-1}
  \left(
  \boldsymbol{g}_k
  +
  \epsilon \boldsymbol{m}_{\rm r,nom}
  \right).
  \label{eq:ewls_estimator}
\end{equation}

The inclusion of the term $\epsilon\boldsymbol{I}_4$ ensures that the matrix $\boldsymbol{S}_k + \epsilon\boldsymbol{I}_4$ is strictly positive definite, guaranteeing the existence of a well-defined inverse. Furthermore, the regularization term in \eqref{eq:ewls_problem} penalizes deviations from the nominal effectiveness $\boldsymbol{m}_{\rm r,nom}$, preventing unrealistic parameter estimates due to sensor noise.
To satisfy the physical constraint that rotors cannot output negative thrust, any negative estimates are clipped to zero.
Furthermore, a rate limit $\Delta m_{\mathrm{r},\max}$ per control cycle is applied to the estimated rotor effectiveness $\hat{\boldsymbol{m}}_{\mathrm{r}}$ between consecutive control cycles to suppress rapid transient variations.

This direct recursive estimation reduces transient estimation errors compared with previous two-step thrust estimation methods~\cite{Muroki2025FaultTolerantControl, Muroki2026SII}. In those methods, the estimated thrust $\hat{f}_{\mr{real}}$ was inherently delayed due to a low-pass filter and iterative Gauss-Newton estimation. Consequently, during rapid input transients, calculating the ratio of the delayed $\hat{f}_{\mr{real}}$ to the current control input $\bs{u}_{\mr{opt}}$ caused transient estimation errors. By computing $\hat{\boldsymbol{m}}_{\mr{r}}$ directly, the proposed method eliminates this ratio calculation and suppresses transient estimation errors.
In addition, the proposed fault diagnosis directly uses the body-frame specific force and angular acceleration without relying on the estimated attitude, thereby preventing errors and delays in attitude estimation from biasing the estimated rotor effectiveness.

\subsection{Dynamic Equilibrium State Optimization and Feasibility Analysis of FTC} \label{sec:dynamic_equilibrium}
In this section, we formulate the DES under fault conditions. This formulation serves two purposes: first, to determine whether a DES with zero vertical acceleration exists subject to the physical constraints, and second, to compute optimal references for NMPC online.

For a more physically intuitive representation of attitude, we introduce ZYX Euler angles $\boldsymbol{\eta}=\bigl( \begin{matrix} \phi & \theta & \psi \end{matrix} \bigr) ^\top$.
For a hovering multicopter under FTC allowing yaw rotation, a DES~\cite{aoki2021nonlinear} is defined as a state where the altitude $z$, roll angle $\phi$, pitch angle $\theta$, Euler yaw rate $\dot{\psi}$, and control inputs $u_i$ ($i=1,\ldots,4$) are constant and the time-averaged horizontal velocity is zero.
In this state, even with thrust asymmetry due to faults, equilibrium of moments and time-averaged horizontal forces is maintained through tilt and yaw rotation.
Physically, this state corresponds to the relaxed hover solution proposed by Mueller et al.~\cite{Mueller2016IJRR}. We use the DES formulation~\cite{aoki2021nonlinear} to explicitly represent the vehicle attitude using Euler angles.
Although yaw rotation is undesirable for onboard camera operation and manual control, it is essential for maintaining flight under severe rotor faults.

Let the steady-state values of each component in the DES be $z_{\mathrm{de}}$, $\theta_{\mathrm{de}}$, $\phi_{\mathrm{de}}$, $\dot{\psi}_{\mathrm{de}}$, and $u_{i\mathrm{de}}$ ($i=1,\ldots,4$).
The angular velocity vector in the DES is constant and expressed as
\begin{equation}
  \boldsymbol{\omega}_{\mathrm{de}} = \dot{\psi}_{\mathrm{de}} \begin{pmatrix}
    -\sin \theta_{\mathrm{de}}                        \\
    \sin \phi_{\mathrm{de}} \cos \theta_{\mathrm{de}} \\
    \cos \phi_{\mathrm{de}} \cos \theta_{\mathrm{de}}
  \end{pmatrix} = \mathrm{const.}
  \label{eq:omega_de}
\end{equation}
In a DES, $\dot{f}_{i\mathrm{de}}=0$ holds in steady state. Substituting $\dot{f}_{i\mathrm{de}}=0$ into the first-order lag model of the rotor thrust \eqref{eq:thrust_lag} yields $f_{i\mathrm{de}}=u_{i\mathrm{de}}$ ($i=1,\ldots,4$). Therefore, from the definition of the rotor effectiveness in \eqref{eq:fault_diagnosis}, the actual rotor thrust in the DES is expressed as $f_{\mathrm{real},i\mathrm{de}}=m_{\mathrm{r}i}u_{i\mathrm{de}}$ ($i=1,\ldots,4$). Then, the estimated actual rotor thrust vector in the DES is defined as
\begin{equation}
\hat{\boldsymbol{f}}_{\mathrm{real,de}}=\hat{\boldsymbol{m}}_{\mathrm{r}}\odot\boldsymbol{u}_{\mathrm{de}},
\label{eq:estimated_actual_des_thrust}
\end{equation}
where $\odot$ represents the element-wise product of vectors (Hadamard product).
As the angular acceleration and vertical acceleration are zero in a DES, equation \eqref{eq:state} yields the DES conditions for the estimated fault state as
\begin{equation}
\begin{aligned}
\boldsymbol{T}\hat{\boldsymbol{f}}_{\mathrm{real,de}}-\boldsymbol{D}\boldsymbol{\omega}_{\mathrm{de}}&=\boldsymbol{\omega}_{\mathrm{de}}\times\boldsymbol{J}\boldsymbol{\omega}_{\mathrm{de}},\\
\sum_{i=1}^{4}\hat{f}_{\mathrm{real},i\mathrm{de}}\cos{\phi_{\mathrm{de}}}\cos{\theta_{\mathrm{de}}}&=mg.
\end{aligned}
\label{eq:dynamic_equilibrium}
\end{equation}
Equation~\eqref{eq:dynamic_equilibrium} comprises four equations in seven unknown variables and nominally leaves three degrees of freedom. To select an optimal DES from the set of feasible solutions, we solve the following optimization problem. The objective is to minimize the square of the yaw angular velocity in the body frame, while satisfying the physical constraints:
\begin{equation}
\begin{aligned}
\underset{\hat{\boldsymbol{f}}_{\mathrm{real,de}},\,\phi_{\mathrm{de}},\,\theta_{\mathrm{de}},\,\dot{\psi}_{\mathrm{de}}}{\operatorname{minimize}}\quad
&\mathcal{J}_{\mathrm{de}}=\omega_{3\mathrm{de}}^{2}\\
&\quad =\left(\dot{\psi}_{\mathrm{de}}\cos{\phi_{\mathrm{de}}}\cos{\theta_{\mathrm{de}}}\right)^{2},\\
\text{subject to}\quad&\text{Equation~}\eqref{eq:dynamic_equilibrium},\\
&\hat{m}_{\mathrm{r}i}u_{\min}\leq\hat{f}_{\mathrm{real},i\mathrm{de}}\leq\hat{m}_{\mathrm{r}i}u_{\max}\\
&\hspace{10em} (i=1,\ldots,4),\\
&|\phi_{\mathrm{de}}|\leq\phi_{\max},\quad|\theta_{\mathrm{de}}|\leq\theta_{\max}.
\end{aligned}
\label{eq:dynamic_equilibrium_optimization}
\end{equation}
The constraints on $\phi_{\mathrm{de}}$ and $\theta_{\mathrm{de}}$ are imposed to prevent excessive tilt angles, as controlling large attitude changes following a fault is difficult and increases the risk of instability~\cite{nan2022nonlinear}. Furthermore, the upper limits $\phi_{\max}$ and $\theta_{\max}$ are chosen to ensure that the yaw component of angular velocity is at least as large as the roll- and pitch-axis components, $|\omega_{3\mathrm{de}}| \ge |\omega_{1\mathrm{de}}|, |\omega_{2\mathrm{de}}|$. A detailed derivation of this condition is provided in the Appendix of~\cite{Muroki2026SII}.

The sequential least squares programming (SLSQP) method is employed to solve this nonlinear optimization problem.
To ensure rapid convergence within each control cycle, it is crucial to provide a high-quality initial guess.
Thus, we define the initial guess based on the horizontal dynamic equilibrium state (HDES)~\cite{ooki2026horizontal}, in which the roll and pitch angles are set to zero ($\phi_{\mathrm{de}}=0, \theta_{\mathrm{de}}=0$).
% The initial guess for the optimization vector is constructed as $\boldsymbol{x}_0 = \begin{pmatrix} \dot{\psi}_0 & 0 & 0 & \hat{f}_{\mathrm{real},1,0} & \hat{f}_{\mathrm{real},2,0} & \hat{f}_{\mathrm{real},3,0} & \hat{f}_{\mathrm{real},4,0} \end{pmatrix}^\top$.
The initial guesses for the actual rotor thrusts $\hat{f}_{\mathrm{real},i,0}$ and Euler yaw rate $\dot{\psi}_0$ are determined explicitly without numerical optimization.
First, the initial guess for the actual rotor thrusts $\hat{f}_{\mathrm{real},i,0}$ is calculated so that they support the quadcopter's weight while minimizing the yaw torque in the following two cases:
\begin{enumerate}
  \item If the condition $\min_i (\hat{m}_{\mathrm{r}i} u_{\max}) \ge mg/4$ holds, indicating that each rotor can provide at least one quarter of the vehicle weight, the initial guess for the actual rotor thrusts is determined to evenly distribute the hovering thrust:
        \begin{equation}
          \hat{f}_{\mathrm{real},i,0} = \frac{mg}{4} \quad (i=1,\dots,4).
          \label{eq:hdes_thrust_equal}
        \end{equation}
  \item Otherwise, if the condition $\min_i (\hat{m}_{\mathrm{r}i} u_{\max}) < mg/4$ holds, the rotors are grouped into two pairs based on their rotational directions: rotors 1--2 and rotors 3--4. To maintain horizontal equilibrium ($\phi_{\mathrm{de}}=\theta_{\mathrm{de}}=0$), the actual thrusts within each diagonal pair must be equal ($\hat{f}_{\mathrm{real},1,0} = \hat{f}_{\mathrm{real},2,0}$ and $\hat{f}_{\mathrm{real},3,0} = \hat{f}_{\mathrm{real},4,0}$). By symmetry, we assume without loss of generality that the pair of rotors 1--2 has the smaller maximum balanced thrust. The thrusts in this weaker pair are set to their maximum balanced thrust, at which the weaker rotor is saturated to minimize the induced yaw torque while supporting the vehicle's weight. The thrust for a single rotor in this pair is therefore limited by the weaker rotor to $\min(\hat{m}_{\mathrm{r}1}, \hat{m}_{\mathrm{r}2}) u_{\max}$. The remaining required thrust is allocated to the other pair (rotors 3--4), yielding the following initial guess for the actual rotor thrusts:
        \begin{equation}
          \begin{aligned}
            \hat{f}_{\mathrm{real},1,0} = \hat{f}_{\mathrm{real},2,0} & = \min(\hat{m}_{\mathrm{r}1}, \hat{m}_{\mathrm{r}2}) u_{\max}, \\
            \hat{f}_{\mathrm{real},3,0} = \hat{f}_{\mathrm{real},4,0} & = \frac{mg - 2\min(\hat{m}_{\mathrm{r}1}, \hat{m}_{\mathrm{r}2}) u_{\max}}{2}.
          \end{aligned}
          \label{eq:hdes_thrust_unbalanced}
        \end{equation}
        If the initial guess in \eqref{eq:hdes_thrust_unbalanced} violates the lower bound in \eqref{eq:dynamic_equilibrium_optimization}, it is clipped to satisfy the thrust constraints prior to optimization.
\end{enumerate}
Subsequently, the initial guess for the Euler yaw rate $\dot{\psi}_0$ is derived from the balance between the yaw torque generated by the rotors and the aerodynamic drag torque about the yaw axis:
\begin{equation}
  \dot{\psi}_0 = \frac{\kappa(-\hat{f}_{\mathrm{real},1,0} - \hat{f}_{\mathrm{real},2,0} + \hat{f}_{\mathrm{real},3,0} + \hat{f}_{\mathrm{real},4,0})}{d_3}.
  \label{eq:hdes_yaw_rate}
\end{equation}
In the online computation, by utilizing this HDES \eqref{eq:hdes_thrust_equal}--\eqref{eq:hdes_yaw_rate} as the initial guess, the optimization solver converges efficiently to a practically useful solution without repeatedly solving the optimization problem from multiple initial points, which was necessary in the previous study~\cite{Muroki2026SII}.
This eliminates the need for offline precomputation, allowing the optimal DES to be computed online at each control cycle. Furthermore, because \eqref{eq:dynamic_equilibrium} does not constrain horizontal forces, optimization problem \eqref{eq:dynamic_equilibrium_optimization} also allows solutions where the quadcopter tilts without yaw rotation and moves horizontally. However, when yaw rotation is unnecessary, this horizontal initial guess already yields zero yaw angular velocity, preventing the solver from converging to such solutions.

By solving the optimization problem in equation \eqref{eq:dynamic_equilibrium_optimization} subject to the conditions in equation \eqref{eq:dynamic_equilibrium}, the DES for a fault condition is determined.
If a solution to the DES optimization problem exists and the obtained angular velocity satisfies $|\omega_{3\mathrm{de}}| \le \omega_{\max}$, the condition $|\omega_{3\mathrm{de}}| \ge |\omega_{1\mathrm{de}}|, |\omega_{2\mathrm{de}}|$ ensures that $|\omega_{1\mathrm{de}}|, |\omega_{2\mathrm{de}}| \le \omega_{\max}$. Consequently, this combined procedure identifies a DES with zero vertical acceleration that satisfies both the thrust and angular velocity constraints. Here, $\omega_{\max}$ is the angular velocity upper bound, which depends on hardware constraints such as gyroscope limits and airframe asymmetry.
Conversely, if no feasible DES is found, the quadcopter is regarded as unable to maintain altitude subject to the given thrust and attitude constraints.
In this study, we do not address the control problem in such a case.
However, an explicit horizontal state that minimizes the downward acceleration under this condition has been derived in~\cite{ooki2026horizontal}.

\subsection{FTC Integrating Fault Diagnosis and Dynamic Equilibrium State into NMPC}
The proposed FTC method integrates the aforementioned fault diagnosis and optimal DES into the NMPC framework, as illustrated in Fig.~\ref{fig:system}.
The proposed method consists of four key components, as detailed in the following subsections.

\subsubsection{Incorporation of Estimated Rotor Effectiveness into the Prediction Model for NMPC} \label{sec:nmpc_prediction}
The estimated rotor effectiveness $\hat{\bs{m}}_\mr{r}$ recursively calculated by \eqref{eq:ewls_estimator} is incorporated into the prediction model of NMPC to reflect the actual thrust generated by each rotor under fault conditions.
Based on the estimated effectiveness $\hat{\bs{m}}_\mr{r}$ and the thrust response $\bs{f}$ described by the first-order lag \eqref{eq:thrust_lag}, the actual thrust is modeled as $\hat{m}_{\mr{r}i} f_i$ ($i=1,\ldots,4$). Therefore, the system's state equation incorporating the fault state is expressed as
\begin{equation}
  \dot{\boldsymbol{x}}_\mr{d}=\left(\begin{array}{c}{{\dot{\boldsymbol{\xi}}}}                                                                                                                            \\
      {{\frac{1}{m} \bs{Q} \left(\begin{array}{lll}
                                         0 & 0 & \sum\limits_{i=1}^4 \hat{m}_{\mr{r}i} f_i
                                       \end{array}\right)^\top-g \bs{e}_{3}^\mr{i}}}                                                                             \\
      \bs{J}^{-1}(\bs{T} \left( \hat{\bs{m}}_\mr{r} \odot \bs{f} \right) - \boldsymbol{\omega} \times \bs{J} \boldsymbol{\omega} - \bs{D} \boldsymbol{\omega}) \\
      {{\frac{1}{2}\bs{\Omega} \boldsymbol{q}}}                                                                                                                \\
      \frac{1}{\sigma} (\boldsymbol{u} - \boldsymbol{f})\end{array}\right).
  \label{eq:state_FTC}
\end{equation}
By using the state equation \eqref{eq:state_FTC} for optimization in NMPC, we calculate the control input $\bs{u}_{\mr{opt}}$ while accounting for the estimated rotor effectiveness $\hat{\bs{m}}_\mr{r}$. Over the prediction horizon, the change in the rotor effectiveness values is assumed negligible. Thus, $\hat{\bs{m}}_\mr{r}$ is treated as a constant in the NMPC optimization at each control cycle.
To prevent NMPC solver failures caused by abrupt parameter changes between control cycles, the rate-limited estimated effectiveness $\hat{\boldsymbol{m}}_{\mathrm{r}}$ derived in Section~\ref{sec:fault_diagnosis} is incorporated into the prediction model \eqref{eq:state_FTC}.

\subsubsection{Online Computation of References for NMPC from Dynamic Equilibrium States}
At each control cycle, the NMPC references for attitude, angular velocity, and control input are computed online by solving the optimization problem \eqref{eq:dynamic_equilibrium_optimization}, so that the quadcopter can maintain altitude with the numerically optimized yaw angular velocity under various fault conditions.
After the DES optimization problem is solved, the optimized actual rotor thrusts are converted into the corresponding rotor thrust inputs as $u_{i\mathrm{de}} = \hat{f}_{\mathrm{real},i\mathrm{de}} / \hat{m}_{\mathrm{r}i}$ ($i=1,\ldots,4$).
When $\hat{m}_{\mathrm{r}i}$ falls below a prescribed threshold, $u_{i\mathrm{de}}$ is set to $u_{\min}$ to prevent division by zero.
Here, $\boldsymbol{\omega}_{\mathrm{de}}$ and $\boldsymbol{u}_{\mathrm{de}}$ serve as the reference values for the angular velocity and control input, respectively.
As the DES has no yaw angle, we track its attitude using the third row of the transformation matrix $\bs{Q}$ introduced in \eqref{eq:state}, whose elements are related to the quaternion and ZYX Euler angles by
\begin{equation}
  \begin{aligned}
    Q_{31} &= 2(q_1q_3 - q_0q_2) = -\sin\theta, \\
    Q_{32} &= 2(q_0q_1 + q_2q_3) = \cos\theta\sin\phi, \\
    Q_{33} &= q_0^2 - q_1^2 - q_2^2 + q_3^2 = \cos\phi\cos\theta.
    \label{eq:Q3j}
  \end{aligned}
\end{equation}
Using the roll and pitch angles $\phi_{\mathrm{de}}$ and $\theta_{\mathrm{de}}$ of the optimal DES, the reference values of these elements are
\begin{equation}
  \begin{aligned}
  Q_{31,\mathrm{de}} &= -\sin\theta_{\mathrm{de}}, \\
  Q_{32,\mathrm{de}} &= \cos\theta_{\mathrm{de}}\sin\phi_{\mathrm{de}}, \\
  Q_{33,\mathrm{de}} &= \cos\phi_{\mathrm{de}}\cos\theta_{\mathrm{de}}.
  \end{aligned}
  \label{eq:Q3j_de}
\end{equation}
The optimal references computed online in each control cycle serve as the reference targets for NMPC to maintain altitude, regardless of fault severity.
In particular, in the case of a severe fault, the optimization in~\eqref{eq:dynamic_equilibrium_optimization} minimizes the square of the yaw angular velocity, so that the resulting references yield the numerically optimized yaw angular velocity.
Note that the position and velocity references can be set to track an arbitrary trajectory $\bs{x}_{\mr{ref}}(t) = \Bigl( \begin{matrix}
      \boldsymbol{\xi}_{\mr{ref}}^\top(t) & \dot{\boldsymbol{\xi}}_{\mr{ref}}^\top(t) \end{matrix} \Bigr)^\top \in \mathbb{R}^{6}$.

\subsubsection{Soft Penalty for Angular Velocity Constraints and Adaptive Yaw Angle Penalty}
To penalize violations of the angular velocity constraints imposed by the hardware and maintain yaw angle control except under severe faults, two penalty terms are added to the cost function of NMPC \eqref{eq:performance_index}.
First, a penalty term $L_{\omega}$ for the angular velocity constraints is introduced.
The penalty function is designed to remain near zero when the angular velocities are well within the feasible limits, to increase sharply near the boundaries, and to increase approximately linearly outside the bounds.
This formulation enables NMPC to penalize violations of the angular velocity constraints over the prediction horizon, ensuring that the optimization problem remains feasible even when the state temporarily violates the angular velocity limits. Specifically, the penalty function is defined as follows:
\begin{equation}
  \begin{aligned}
  L_{\omega}(\tau) = c_{\omega} \sum_{i=1}^3 \frac{1}{2} \omega_i(\tau) &\bigl[ \tanh(\gamma_{\omega}(\omega_i(\tau) - \omega_{\max})) \\
  &- \tanh(\gamma_{\omega}(\omega_{\min} - \omega_i(\tau))) \bigr],
  \end{aligned}
  \label{eq:penalty}
\end{equation}
where $c_{\omega}$ is the penalty weight, $\gamma_{\omega}$ is a positive constant controlling the slope of the penalty function near the bounds, and $\omega_{\min}=-\omega_{\max}$.

% \begin{figure}[pos=tb]
%   \centering
%   \begin{minipage}{0.48\linewidth}
%     \centering
%     \includegraphics[width=\linewidth]{image/penalty_omega}
%     \caption{Penalty function for angular velocity constraints}
%     \label{fig:penalty_omega}
%   \end{minipage}
%   \hfill
%   \begin{minipage}{0.48\linewidth}
%     \centering
%     \includegraphics[width=\linewidth]{image/penxalty_psi}
%     \caption{Adaptive penalty for yaw attitude tracking}
%     \label{fig:penalty_psi}
%   \end{minipage}
% \end{figure}

Second, we introduce the following yaw attitude penalty term $L_{\psi}$ to maintain yaw angle control under fault-free and minor fault conditions while sacrificing it under severe faults. Over the prediction horizon $\tau \in [t, t+T_p]$, the yaw-angle term is defined as
\begin{equation}
  L_{\psi}(\tau; \omega_3(t)) = \frac{c_{\psi} \left( -q_0(\tau) \sin\frac{\psi_{\mathrm{ref}}(\tau)}{2} + q_3(\tau) \cos\frac{\psi_{\mathrm{ref}}(\tau)}{2} \right)^2}{\exp(\gamma_{\psi} \omega_3(t)^2)},
  \label{eq:yaw_slow_penalty}
\end{equation}
where $c_{\psi}$ is the yaw penalty weight, $\psi_{\mathrm{ref}}$ is the target yaw angle, and $\gamma_{\psi}$ is a positive constant representing the weighting coefficient for the yaw angular velocity.
Assuming small roll and pitch angles, the quaternion components satisfy $q_0 \approx \cos(\psi/2)$ and $q_3 \approx \sin(\psi/2)$.
Because $-q_0 \sin(\psi_{\mathrm{ref}}/2) + q_3 \cos(\psi_{\mathrm{ref}}/2) \approx \sin((\psi - \psi_{\mathrm{ref}})/2) \approx (\psi - \psi_{\mathrm{ref}})/2$ for small yaw angle errors, the numerator is approximately proportional to the squared yaw angle error $(\psi - \psi_{\mathrm{ref}})^2$.
% Assuming small roll and pitch angles, the numerator can be regarded as an approximation of the squared yaw angle error.
Here, $\omega_3(t)$ denotes the yaw angular velocity obtained from the current state measurement and is held constant as a fixed parameter throughout the NMPC horizon. Holding $\omega_3(t)$ constant prevents the optimizer from increasing the denominator to reduce the cost.
This formulation ensures a smooth transition of the controller's behavior: under fault-free and minor fault conditions where the yaw angular velocity $|\omega_3(t)|$ is small, the denominator of \eqref{eq:yaw_slow_penalty} is close to 1, and the yaw angle error is penalized to enforce yaw tracking. However, when a severe fault occurs and the quadcopter begins rapid yaw rotation, the resulting large $|\omega_3(t)|$ causes the denominator to increase exponentially, which automatically suppresses the yaw angle penalty.
Consequently, the controller sacrifices yaw angle control under severe faults.
Because this penalty suppression is driven by the measured yaw angular velocity without relying on fault diagnosis, it responds directly to the yaw rotation induced by an imbalance in yaw torque due to faults. This prevents performance degradation caused by attempting to control the yaw angle during diagnosis delays.

\subsubsection{Formulation of the NMPC Cost Function}
When using a quadratic cost, large transient tracking errors under fault conditions yield large gradients that can cause solver failure in NMPC. To prevent this solver failure, the cost function of NMPC \eqref{eq:performance_index} is formulated using the pseudo-Huber loss function. Based on the previously defined references and penalty terms, the stage cost $L$ and terminal cost $\varphi$ are defined as follows:
\begin{align}
  L \big(\bs{x}_{\mr{d}}(\tau),\bs{u}(\tau)\big)
  &= \sum_{i=1}^3 s_i \ell_{\delta}(\xi_{i} - \xi_{i\mr{ref}}) \notag \\
  &\quad + \sum_{i=1}^3 s_{i+3} (\dot{\xi}_{i} - \dot{\xi}_{i\mr{ref}})^2 \notag \\
  &\quad + \sum_{i=1}^2 s_{i+6} (\omega_i - \omega_{i\mr{de}})^2 \notag \\
  &\quad + s_9 \ell_{\delta}(\omega_3 - \omega_{3\mathrm{de}}) \notag \\
  &\quad + \sum_{i=1}^3 s_{i+9} \left( Q_{3i} - Q_{3i,\mathrm{de}} \right)^2 \label{eq:cost_L_FTC} \\
  &\quad + \sum_{i=1}^4 r_i (u_i - u_{i\mr{de}})^2 \notag \\
  &\quad + \sum_{i=1}^4 r_{\Delta u} (u_i - f_i)^2 \notag \\
  &\quad - \sum_{i=1}^4 r'_i u'_i + L_{\omega} + L_{\psi}, \notag \\
  \varphi \big(\bs{x}_{\mr{d}}(t+T_p)\big)
  &= \sum_{i=1}^3 s_{i+12} \left( Q_{3i} - Q_{3i,\mathrm{de}} \right)^2, \label{eq:cost_varphi}
\end{align}
% Pseudo-Huber lossを引用する
where $s_i\ (i=1, \dots, 12)$ are the weights for the states in the stage cost, $s_{13}$, $s_{14}$, and $s_{15}$ are the attitude weights for the terminal cost, and $r_i\ (i=1, \dots, 4)$, $r_{\Delta u}$, and $r'_i\ (i=1, \dots, 4)$ are the weights for the control inputs, control input variations, and dummy inputs, respectively.
Here, $\ell_{\delta}(e)$ is the pseudo-Huber loss function~\cite{Hartley2003Multiple}, which is smooth everywhere, behaving quadratically for small errors and approximately linearly for large errors:
\begin{equation}
  \ell_{\delta}(e) = \delta^2 \left( \sqrt{1 + \left(\frac{e}{\delta}\right)^2} - 1 \right),
  \label{eq:pseudo_Huber}
\end{equation}
where $e$ is the tracking error, and $\delta$ is the loss threshold parameter. The pseudo-Huber loss improves numerical stability against large transient tracking errors in the position and yaw angular velocity~\cite{Zhang2023CAC}.
Note that the dummy input $u'_i$ is introduced to handle inequality constraints in the numerical solution of NMPC.
The optimal control input $\bs{u}_{\mr{opt}}(\tau)$ is determined by minimizing the formulated cost function. This cost function evaluates the error between the predicted states and inputs and their online-computed references, which are based on the estimated fault state and optimal DES over the prediction horizon.
The first five terms of the stage cost \eqref{eq:cost_L_FTC} penalize tracking errors for the reference states. The sixth term penalizes deviations of the control inputs from the DES references.
The seventh term penalizes the difference between the control input $u_i$ and the thrust response $f_i$, suppressing rapid chattering in the control inputs and improving the stability of the response on real hardware. The eighth term uniquely determines the sign of the dummy input $u'_i$ and prevents NMPC solver failures.
Omitting position, velocity, and angular velocity errors from the terminal cost $\varphi$ stabilizes the optimization solver even in real hardware environments characterized by measurement noise and delays. This formulation is based on the parameter tuning results presented in Section~\ref{sec:simulation_experiments}.

%%%%%%%%%%%%%%%%%%%%%%%%%%%%%%%%%%%%%%%%%%%%%%%%%%%%%%%%%%%%%%%%%%%%%%%%%%%%%%%%
\section{Simulations and Experiments} \label{sec:simulation_experiments}
%%%%%%%%%%%%%%%%%%%%%%%%%%%%%%%%%%

%%===========================================================================
\subsection{Experimental Platform}
\label{sec:exp_platform}
%%===========================================================================

% --- 機体全体図（左）と台形フィン部分（右）の横並び図 ---
\begin{figure}[pos=tb]
  \centering
  \begin{subfigure}[pos=b]{0.48\linewidth}
    \centering
    \includegraphics[width=\linewidth]{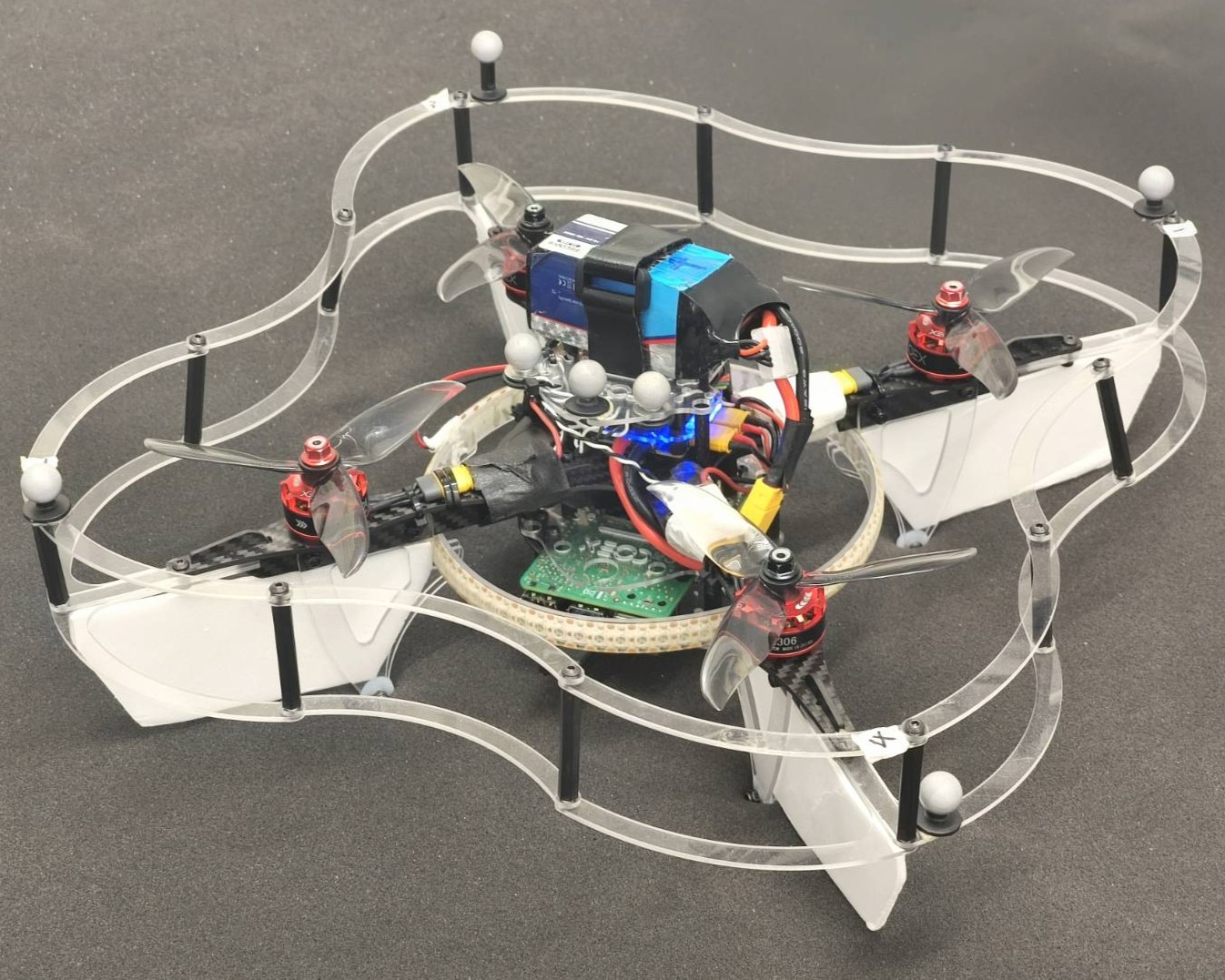}
    \caption{Overview of the quadcopter equipped with a Raspberry Pi 5, a Pixracer, and drag fins.}
    \label{fig:clover_overview}
  \end{subfigure}
  \hfill
  \begin{subfigure}[pos=b]{0.48\linewidth}
    \centering
    \includegraphics[width=\linewidth]{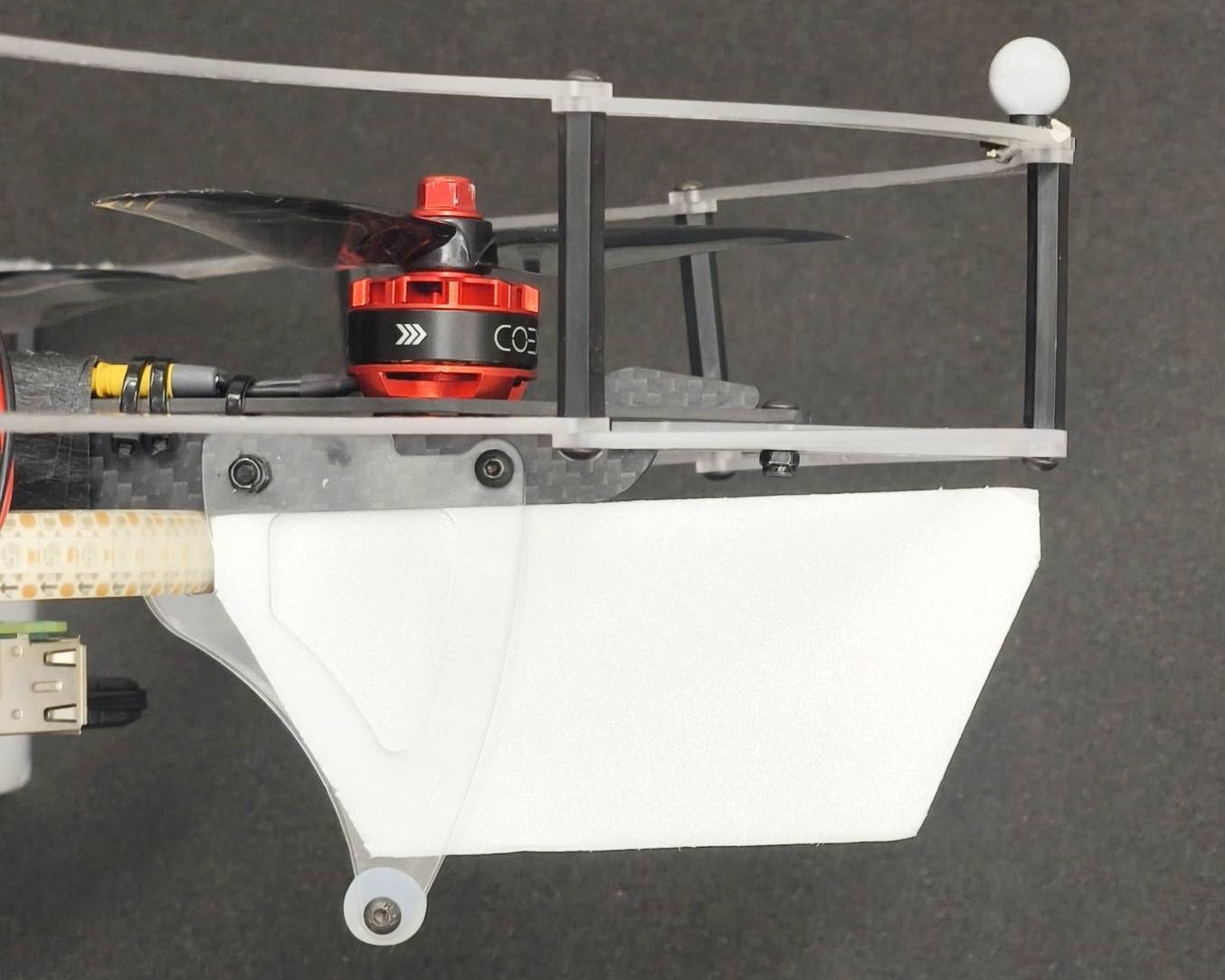}
    \caption{Polystyrene foam fins attached beneath each landing leg to increase drag.}
    \label{fig:drag_fin}
  \end{subfigure}
  \caption{Customized COEX Clover~4.2 quadcopter used in the experiments.}
  \label{fig:platform}
\end{figure}
%---
The proposed method was validated through both simulations and hardware experiments using a customized COEX Clover~4.2 quadcopter~\cite{Coex-clover}, as shown in Fig.~\ref{fig:platform}.
The quadcopter is equipped with a Raspberry~Pi~5~\cite{RaspberryPi5} running ROS~2~\cite{ros2} as the onboard computer
and a Pixracer running PX4~\cite{px4} as the flight controller.
The physical parameters were identified and are listed in Table~\ref{tb:physical_parameters}.
The moments of inertia were identified via a bifilar pendulum method~\cite{krznar2018online}.
Using a six-axis force/torque sensor, we identified the thrust limits and reaction torque coefficient and calibrated the relationship among rotor thrust, battery voltage, and pulse width modulation (PWM) commands.
Based on the DC motor voltage balance~\cite{Krishnan2001DCMachine} and rotor aerodynamics~\cite{BeardMcLain2012Propulsion}, the calibration model is expressed as
\begin{equation}
  \mathrm{PWM} = 312.3 \frac{f_{\mathrm{meas}}/\alpha_{\mathrm{thrust}}}{V} + 1833 \frac{\sqrt{f_{\mathrm{meas}}/\alpha_{\mathrm{thrust}}}}{V} + 1170,
  \label{eq:pwm_thrust_fit}
\end{equation}
where $f_{\mathrm{meas}}$ is the measured rotor thrust and $V$ is the battery voltage.
To compensate for rotor mounting misalignment and aerodynamic interference from the complete airframe, the thrust correction factor $\alpha_{\mathrm{thrust}} = 0.896$ was determined from hovering flight data.
In addition, the rotational drag coefficient about the yaw axis was determined from flight data during multiple steady yaw rotations.
The angular velocity bound $\omega_{\max}$ was set conservatively to $250\,\mathrm{deg/s} = 4.36\,\mathrm{rad/s}$, although the IMU on this quadcopter can measure higher angular velocities. This conservative value was chosen to account for the measurement range of a low-cost IMU and the asymmetry inherent in a practical quadcopter.

Inspired by the approach of~\cite{yeom2024experimental}, we attached trapezoidal polystyrene foam fins with overall dimensions of $125\,\mathrm{mm} \times 52\,\mathrm{mm}$, cut from a $0.3\,\mathrm{mm}$-thick board, beneath each landing leg to increase the rotational drag about the yaw axis and thereby reduce the post-fault yaw angular velocity, as shown in Fig.~\ref{fig:drag_fin}.
The fins increased the rotational drag coefficient $d_3$ from $0.0027$ to
$0.0068\,\mathrm{N{\cdot}m{\cdot}s}$, a factor of approximately~2.5.
These fins were simple to fabricate and install and added only approximately $5 \,\mathrm{g}$ to the total mass, with a negligible effect on the flight performance.

%%%%%%%%%%%%%%%%%%%%%%%%%%%%%%%%%
%%%機体の物理パラメータの表（実機値，drag追加後）
\begin{table}[tb]
  \caption{Physical parameters of the experimental Clover~4.2 quadcopter}\label{tb:physical_parameters}
  \begin{tabular*}{\tblwidth}{@{} C p{4.65cm} C @{}}
    \toprule
    Symbol & Meaning & Value \\ \midrule
    $m$             & Quadcopter mass & $0.857\,\mathrm{kg}$ \\
    $u_{\max}$      & Maximum thrust of a rotor & $8.79\,\mathrm{N}$ \\
    $u_{\min}$      & Minimum thrust of a rotor & $0.264\,\mathrm{N}$ \\
    $\omega_{\max}$ & Angular velocity limit & $4.36\,\mathrm{rad/s}$ \\
    $l$             & Distance from center of mass to each rotor & $0.117\,\mathrm{m}$ \\
    $\kappa$        & Proportionality coefficient between reaction torque about the yaw axis and thrust & $0.00929\,\mathrm{m}$ \\
    $\sigma$        & Time constant of first-order thrust lag & $0.040\,\mathrm{s}$ \\[4pt]
    \begin{tabular}{@{}c@{}}$J_{xx}$\\$J_{yy}$\\$J_{zz}$\end{tabular} &
    Principal moments of inertia &
    \begin{tabular}{@{}c@{}}$0.00430$\\$0.00448$\\$0.00692$\end{tabular}$\,\mathrm{kg{\cdot}m^2}$ \\[12pt]
    \begin{tabular}{@{}c@{}}$d_{1}$\\$d_{2}$\\$d_{3}$\end{tabular} &
    Rotational drag coefficients &
    \begin{tabular}{@{}c@{}}$0.0030$\\$0.0030$\\$0.0068$\end{tabular}$\,\mathrm{N{\cdot}m{\cdot}s}$ \\ \bottomrule
  \end{tabular*}
\end{table}
%%%%%%%%%%%%%%%%%%%%%%%%%%%%%%%%%
\subsection{Feasibility Analysis by Dynamic Equilibrium State Optimization}
The existence of a feasible DES was evaluated through DES optimization, as described in Section~\ref{sec:dynamic_equilibrium}. The effectiveness values $\hat{m}_{\mr{r}i}$ of two rotors were independently varied from 0 to 1, while the remaining two rotors were assumed to be healthy ($\hat{m}_{\mr{r}i} = 1$). Subsequently, we performed optimization to find the DES. Two fault cases were considered based on the quadcopter's symmetry: one where the faulty rotors were diagonally opposite, and another where they were adjacent. First, we verified the existence of a solution to the optimization problem. Then, if a solution existed, the resulting angular velocity was checked to determine whether it satisfied the constraint.
%  Based on these criteria, the feasibility of FTC was comprehensively determined.
The values of $(\hat{m}_{\mr{r}1},\hat{m}_{\mr{r}2})$ and $(\hat{m}_{\mr{r}1},\hat{m}_{\mr{r}3})$ for the two faulty rotors were discretized into a $201 \times 201$ grid, and the optimization was performed at each grid point.

\begin{figure}[pos=tb]
  \centering
  \begin{subfigure}{\linewidth}
    \centering
    \includegraphics[width=\linewidth]{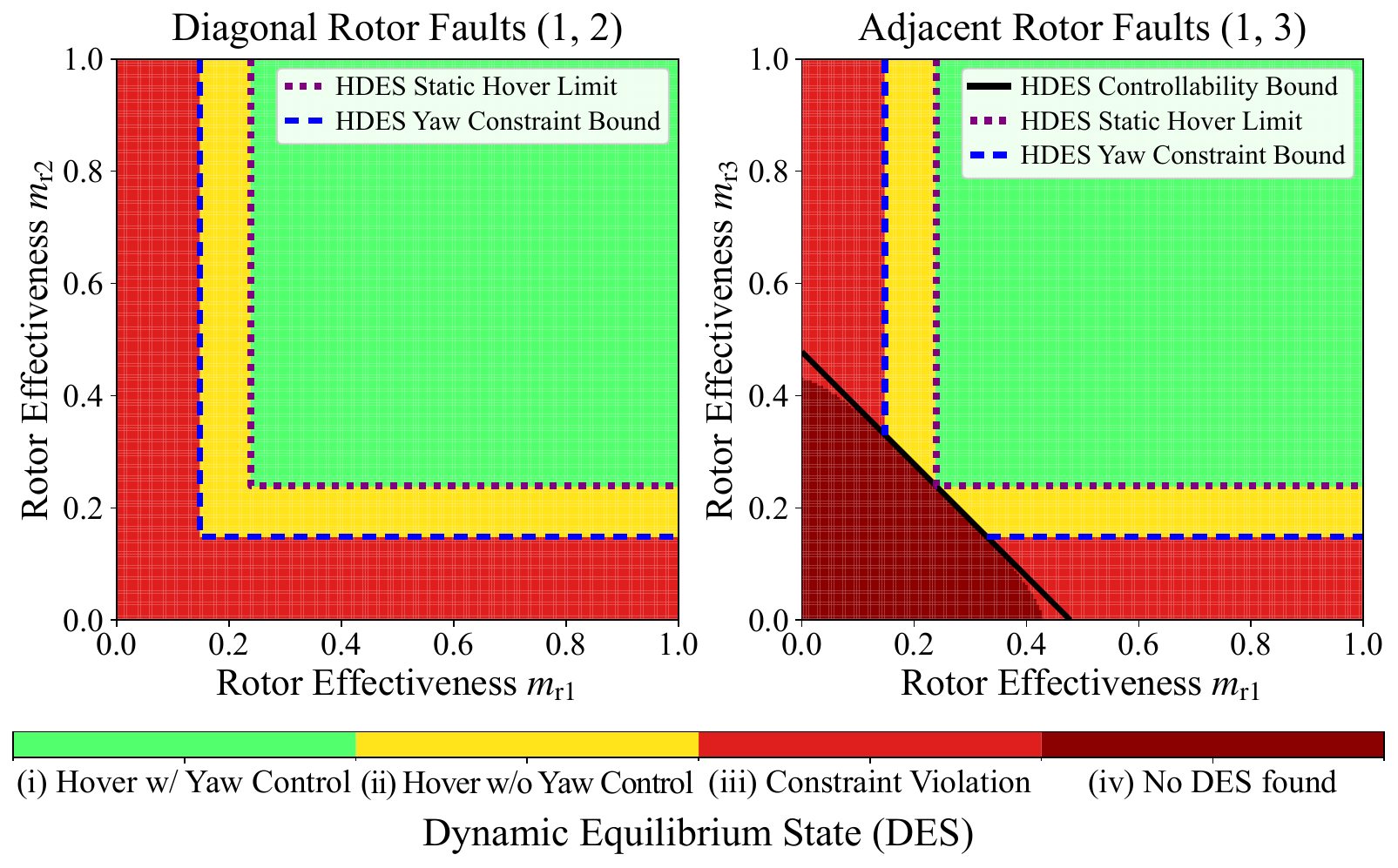}
    \caption{With drag fins ($d_3 = 0.0068$)}
    \label{fig:dynamic_equilibrium_withfin}
  \end{subfigure}
  \vspace{0.5mm}

  \begin{subfigure}{\linewidth}
    \centering
    \includegraphics[width=\linewidth]{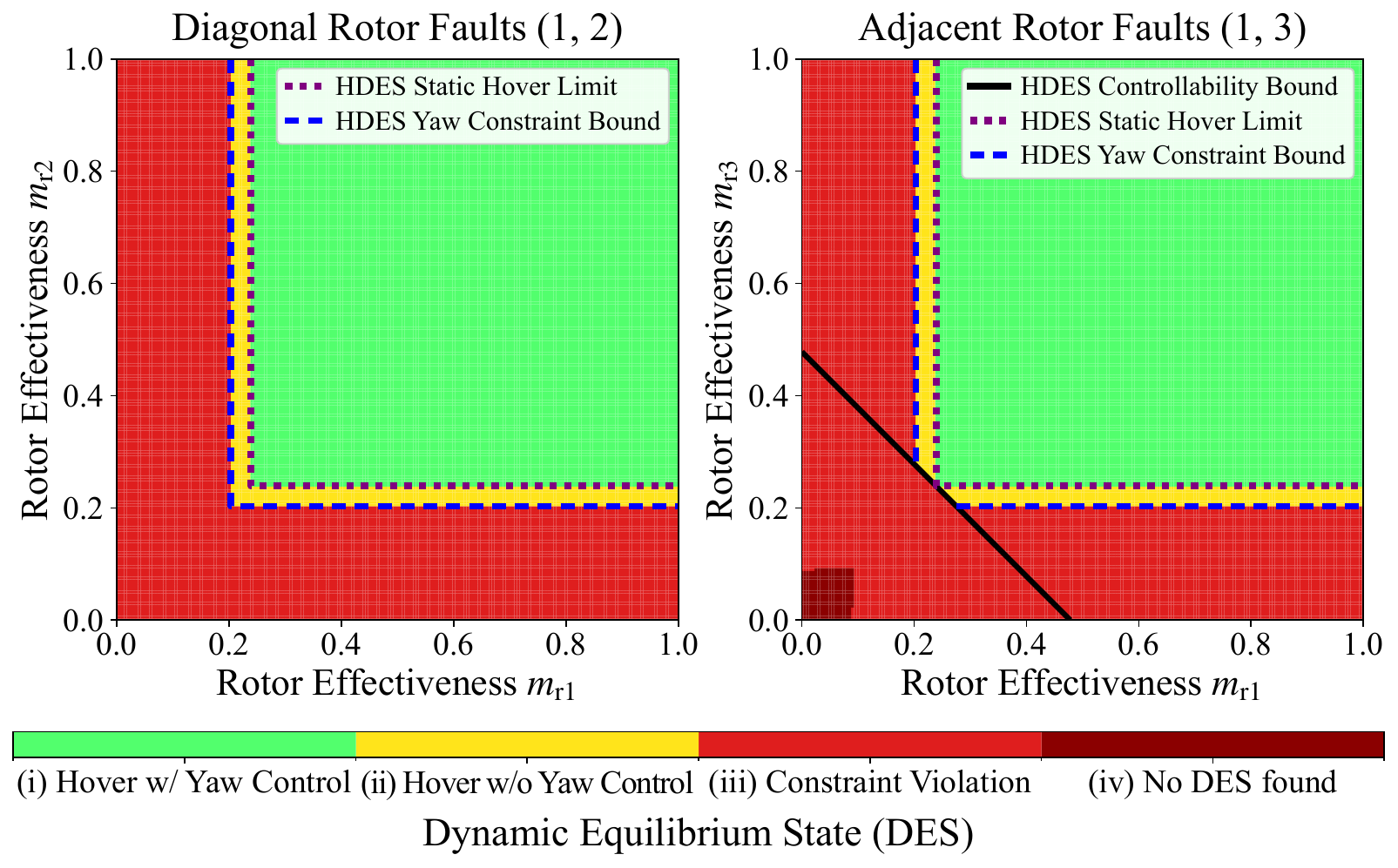}
    \caption{Without drag fins ($d_3 = 0.0027$). To find solutions with large tilt angles under severe adjacent rotor faults, initial guesses with nonzero roll and pitch angles were provided in addition to the HDES.}
    \label{fig:dynamic_equilibrium_nofin}
  \end{subfigure}
  \caption{Classification of DES existence under two-rotor faults based on DES optimization.
    (i) Hover with yaw control: sufficient rotor effectiveness to maintain altitude with yaw control.
    (ii) Hover without yaw control: altitude maintained with yaw rotation.
    (iii) Constraint violation: a DES exists but $|\omega_{3\mathrm{de}}|$ exceeds $\omega_{\max}$.
    (iv) No DES found: no feasible DES was found under thrust and attitude constraints.
    The lines indicate the analytical boundaries of the HDES.}
  \label{fig:dynamic_equilibrium_sim}
\end{figure}

Figure~\ref{fig:dynamic_equilibrium_withfin} shows the results of classifying the existence of a DES and the analytical boundaries of the HDES~\cite{ooki2026horizontal}.
The mean optimization time per grid point was $0.699 \,\mathrm{ms}$.
%%%%%%%%%%%%%%%%%%%%%%%%%%%%%%%%%%
%%%動的平衡状態最適化のシミュレーション結果の図（カラーを見やすく修正）
%%%%%%%%%%%%%%%%%%%%%%%%%%%%%%%%%%
The left panel shows the results for diagonal rotor faults, and the right panel shows the results for adjacent rotor faults.
In both cases, for minor faults, the optimizer finds a DES with zero yaw angular velocity, as the loss of thrust can be compensated by increasing the control inputs of the faulty rotors within the rotor thrust constraints.
Conversely, for severe faults, the optimizer finds a DES requiring yaw rotation, and as the rotor effectiveness decreases further, the magnitude of the yaw angular velocity increases and eventually exceeds the angular velocity limit.
When two adjacent rotors fail severely and simultaneously, no feasible DES is found. This is because the remaining two adjacent rotors are unable to generate the necessary torque to control the roll and pitch attitudes.
In contrast, when two diagonal rotors fail completely, the quadcopter can maintain a DES. This is because the remaining two rotors are located diagonally, allowing them to control the pitch and roll attitudes, and the rotor-induced yaw torque is balanced by aerodynamic drag.

% The results in Fig.~\ref{fig:dynamic_equilibrium_sim} are physically consistent and demonstrate that the feasibility of FTC can be evaluated by optimizing the DES.
Furthermore, to validate the DES optimization and evaluate the effect of allowing the quadcopter to tilt, we compare the optimization results in Fig.~\ref{fig:dynamic_equilibrium_withfin} with the analytical boundaries of the HDES.
% For a single-rotor fault, the difference between the flyable without yaw loss and flyable with yaw loss regions is less than 0.1 percentage points.
For a single-rotor fault, the boundary between the hover with yaw control and hover without yaw control regions obtained by the optimization differs from the analytical hovering limit of the HDES by less than $1.0 \times 10^{-5}$ in rotor effectiveness, which is negligible.
This indicates that the optimization result is consistent with the analytical results for hovering without yaw rotation obtained from the HDES.
The boundary between the hover without yaw control and constraint violation regions is obtained at an effectiveness of $0.1469$ by the optimization, compared with $0.1481$ from the HDES analysis.
The difference of $0.0012$ indicates that tilting the quadcopter by a small angle slightly reduces the magnitude of the yaw angular velocity.

Next, to analyze the effect of increasing the rotational drag, the DES optimization results using the rotational drag coefficient without the fins are also shown in Fig.~\ref{fig:dynamic_equilibrium_nofin}.
This figure shows that decreasing the rotational drag reduces the region in which the optimized DES satisfies the angular velocity constraint but expands the region within which a feasible DES is found.
The decreased rotational drag increases the rotor effectiveness at which the magnitude of the yaw angular velocity first reaches the angular velocity limit, from $0.147$ to $0.194$.
For adjacent rotor faults, the smaller rotational drag increases the difference between the feasible regions obtained by the DES optimization and the HDES analysis.
This demonstrates that a small rotational drag enhances the effectiveness of tilting the quadcopter to maintain the DES.
Thus, for a quadcopter capable of sustaining large tilt angles and the magnitude of the yaw angular velocity above $20\,\mathrm{rad/s}$, the analysis suggests that reducing the rotational drag can expand the feasibility region of FTC.
Although this section is focused on two-rotor faults, the existence of a feasible DES for faults involving three or four rotors can be evaluated likewise.

\subsection{Simulations of FTC}
\label{sec:sim_ftc}
%%%%%%%%%%%%%%%%%%%%%%%%%%%%%%%%%
%%%評価関数の重みの表
\begin{table}[bt]
  \caption{Weights of the NMPC cost function used in the simulations and hardware experiments}\label{tb:weight}
  \begin{tabular*}{\tblwidth}{@{} LCC @{}}
    \toprule
    Symbol              & Simulation                  & Hardware                  \\
    \midrule
    $s_{1,2}$          & $1.276 \times 10^5$  & $9.615 \times 10^4$   \\
    $s_3$              & $3.62 \times 10^4$   & $3.39 \times 10^4$    \\
    $s_{4,5}$          & $1.999 \times 10^4$  & $2.21 \times 10^3$    \\
    $s_6$              & $8.9 \times 10^2$    & $6.76 \times 10^3$    \\
    $s_{7,8}$          & $2.27 \times 10^2$   & $1.55 \times 10^2$    \\
    $s_9$              & $1$                  & $7$                   \\
    $s_{10, 11, 12}$   & $7.22 \times 10^3$   & $9.91 \times 10^3$    \\
    $s_{13, 14, 15}$   & $7.22 \times 10^3$   & $8.02 \times 10^3$    \\
    $r_{1, \dots, 4}$  & $1$                  & $1$                   \\
    $r_{\Delta u}$     & $1$                  & $4$                   \\
    $r'_{1, \dots, 4}$ & $1$                  & $0.1$                 \\
    $c_{\omega}$       & $10$                 & $10$                  \\
    $c_{\psi}$         & $100$                & $100$                 \\
    \bottomrule
  \end{tabular*}
\end{table}
%%%%%%%%%%%%%%%%%%%%%%%%%%%%%%%%%
%%%NMPCの計算パラメータの表
\begin{table}[bt]
  % \caption{NMPCの計算パラメータ}
  \caption{Parameters of NMPC}\label{tb:parameter_nmpc}
  \begin{tabular*}{\tblwidth}{@{} C p{4.8cm} C @{}}
    \toprule
    Symbol                & Meaning                                                                                                    & Value                         \\ \midrule

    $\alpha_{\mr{NMPC}}$ & Parameter related to the length of the time-varying prediction horizon & $2.0\mathrm{\,s^{-1}}$        \\
    $k_{\max}$           & Maximum number of GMRES iterations                                                                         & $20$                          \\
    $N$                  & Number of discretization grids                                                                             & $50$                          \\
    $\Delta t$           & Sampling period                                                                                            & $2.78\mathrm{\,ms}$           \\
    $\gamma_{\omega}$    & Slope parameter of the angular velocity penalty                                                            & $10$                        \\
    $\delta_{p,xy}$      & Pseudo-Huber loss threshold for horizontal position                                                        & $0.2\mathrm{\,m}$             \\
    $\delta_{p,z}$       & Pseudo-Huber loss threshold for vertical position                                                          & $0.3\mathrm{\,m}$             \\
    $\delta_{\omega,z}$  & Pseudo-Huber loss threshold for yaw angular velocity                                                       & $0.3\mathrm{\,rad/s}$         \\
    $\gamma_{\psi}$      & Weighting coefficient for the yaw angular velocity                                                            & $4.394\mathrm{\,rad^{-2}s^2}$ \\
    \bottomrule
  \end{tabular*}
  % \vspace{-2mm}
\end{table}
%%%%%%%%%%%%%%%%%%%%%%%%%%%%%%%%%
%%% 故障診断およびオンラインDES最適化のパラメータの表
\begin{table}[tb]
  \caption{Parameters of fault diagnosis and online DES optimization}\label{tb:parameter_fd_des}
  \begin{tabular*}{\tblwidth}{@{} C p{5.0cm} C @{}}
    \toprule
    Symbol                & Meaning                                                                         & Value                \\ \midrule
    $\lambda$             & Forgetting factor of EWLS                                                       & $0.5$                \\
    $\epsilon$            & Regularization parameter of EWLS                                                & $0.1$                \\
    $\tau_{\mr{f}}$       & Filter time constant for estimated effectiveness $\hat{\bs{m}}_{\mr{r}}$       & $0.2\mathrm{\,s}$    \\
    $\alpha_{\mr{ref}}$   & Smoothing factor of low-pass filter for DES references                          & $0.05$               \\
    $\Delta m_{\mr{r},\max}$ & Rate limit for estimated effectiveness $\hat{\bs{m}}_{\mr{r}}$ per control cycle     & $0.015$              \\
    $\phi_{\max}, \theta_{\max}$ & Roll and pitch angle limits for DES optimization                          & $0.666\mathrm{\,rad}$ \\
    \bottomrule
  \end{tabular*}
\end{table}
%%%%%%%%%%%%%%%%%%%%%%%%%%%%%%%%%
To validate the effectiveness of the FTC strategy, we performed a simulation of FTC using NMPC with the references from the DES as shown in Fig.~\ref{fig:system}. For the NMPC implementation, we used AutoGenU for Jupyter~\cite{autogenu-jupyter,katayama2020autogenu}, an automatic code generation tool for NMPC using the C/GMRES method. The optimal control input $\bs{u}_{\mr{opt}}$ was calculated in real time by calling a C++ library generated by AutoGenU through a Python interface.
Fault diagnosis and DES optimization were performed in real time, concurrently with the NMPC calculations.
Identical model parameters were used for the simulations and NMPC.
% The entire process of fault diagnosis and FTC is shown in Fig.~\ref{fig:system}.
% Here, LPF is a low-pass filter used to remove sensor noise added to simulate a hardware environment.
The weights for the state and control inputs in the cost function were set to constants independent of the fault state, as shown in Table~\ref{tb:weight}.
For the simulation, the final length of the prediction horizon $T_\mr{f}$ and the stabilization parameter of C/GMRES $\zeta$ were set to $0.28\mathrm{\,s}$ and $350\mathrm{\,s^{-1}}$, respectively, and the other parameters for NMPC, fault diagnosis, and online DES optimization are listed in Tables~\ref{tb:parameter_nmpc} and \ref{tb:parameter_fd_des}.
%  The sampling period was set to $2.78 \mathrm{\,ms}$ ($1/360\mathrm{\,s}$), as prior tests on a Raspberry Pi 4~\cite{RaspberryPi4} showed $1.7\mathrm{\,ms}$ computation time.
To evaluate the trajectory tracking performance under rotor faults, the reference trajectory was set to a circular trajectory with a radius of $0.5\mathrm{\,m}$ and a period of $5\mathrm{\,s}$ at a constant altitude.
Under this condition, we verified that the proposed method tracked the reference trajectory while minimizing the yaw angular velocity for various rotor faults.

\begin{figure*}[tb]
  \centering
  \includegraphics[width=1.0\linewidth]{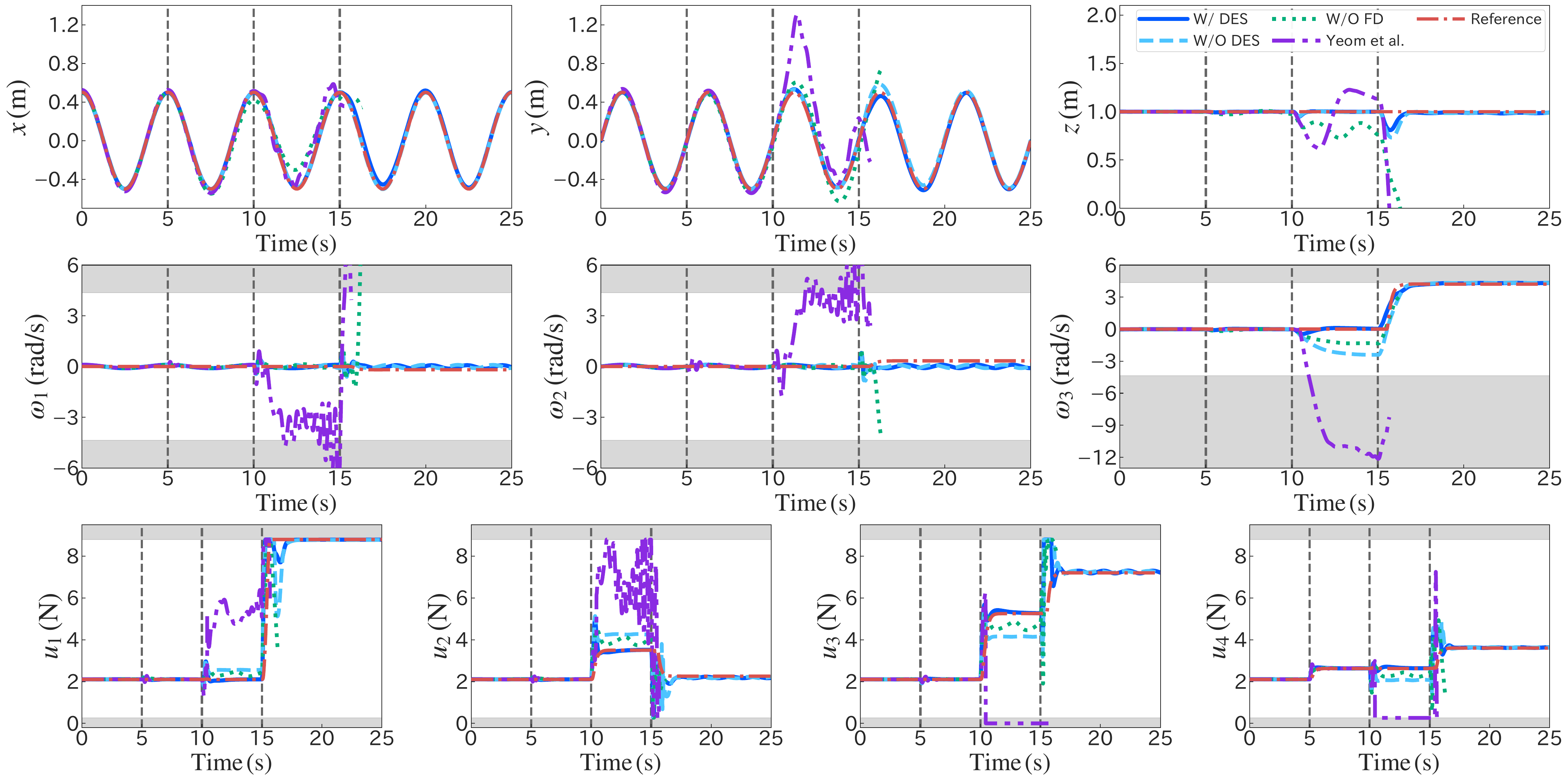}
  \caption{Comparison of the time histories of position, angular velocity, and control inputs under the proposed method (W/ DES), W/O DES, W/O FD, and the scheme of Yeom et al.~\cite{yeom2024experimental} in the simulation.
    A 20\% effectiveness loss is introduced in rotor~4 at $t=5 \mathrm{\,s}$, followed by 40\% and 60\% losses in rotors~2 and~3, respectively, at $t=10 \mathrm{\,s}$, and an 85\% loss in rotor~1 at $t=15 \mathrm{\,s}$.
    The time histories are plotted only until the altitude drops below 0 m.
    The reference values of $\boldsymbol{\omega}$ and $\boldsymbol{u}$ are provided by the DES for the proposed method.
    Note that W/ DES, W/O DES, and W/O FD denote the proposed method with references from the DES, the controller using fixed references, and the controller without fault diagnosis, respectively.}
  \label{fig:simulation}
\end{figure*}

In a 25-second simulation, we considered a three-stage fault scenario involving four rotors as follows: i) At $t=5 \mathrm{\,s}$, the effectiveness of rotor~4 was reduced by 20\% ($m_{\mr{r}4} = 0.80$). ii) At $t=10 \mathrm{\,s}$, the effectiveness of rotor~2 was reduced by 40\% ($m_{\mr{r}2} = 0.60$), and that of rotor~3 was reduced by 60\% ($m_{\mr{r}3} = 0.40$). iii) At $t=15 \mathrm{\,s}$, the effectiveness of the remaining healthy rotor (rotor~1) was reduced by 85\% ($m_{\mr{r}1} = 0.15$).
By directly solving the DES optimization problem for the three fault stages, a DES with zero yaw angular velocity was obtained for the first two stages up to $t=15 \mathrm{\,s}$. For the severe fault after $t=15 \mathrm{\,s}$, a DES was obtained by allowing a yaw angular velocity of $4.204\mathrm{\,rad/s}$, which is close to the boundary of the angular velocity constraint. Fault conditions involving larger effectiveness losses, such as a complete loss of rotor effectiveness, violate the angular velocity constraint and are therefore not addressed here.
The simulation results are shown in Fig.~\ref{fig:simulation}. In each plot, the fault initiation times $t=5,\, 10,\, 15 \mathrm{\,s}$ are indicated by vertical dashed lines. The gray shaded areas represent regions where the angular velocity and control input constraints are violated. The references in the cost function are indicated by dash-dotted lines.

%%%%%%%%%%%%%%%%%%%%%%%%%%%%%%%%%%
%%% 比較グラフ図 %%%
%%%シミュレーション結果の図
%%%%%%%%%%%%%%%%%%%%%%%%%%%%%%%%%%
For the minor faults up to $t=15 \mathrm{\,s}$, the circular trajectory was tracked with zero yaw angular velocity, except for the transient immediately after the fault occurrence. For the subsequent severe fault after $t=15 \mathrm{\,s}$, the quadcopter continued to track the circular trajectory while maintaining altitude, allowing yaw rotation within the constraints. The maximum error in the vertical position after the severe fault was approximately $19\mathrm{\,cm}$, and the altitude rapidly converged to the reference. In the steady state after each fault, the angular velocity and control input tracked the reference values derived from the DES, indicating that the controller successfully minimized the yaw angular velocity.

To validate the effectiveness of the proposed method, comparative simulations were performed with fixed references for attitude, angular velocity, and control input (W/O DES), without fault diagnosis (W/O FD), and with the geometric fault-tolerant control scheme of Yeom et al.~\cite{yeom2024experimental}.
For W/O FD, the rotor effectiveness $\hat{m}_{\mr{r}i}$ used in the controller was fixed at the nominal value of $1.0$.
To ensure a fair comparison, W/O DES and W/O FD used the same NMPC cost function, weights, and parameters as the proposed method.
The scheme of Yeom et al.~\cite{yeom2024experimental} integrates $\mathcal{L}_1$ adaptation-based fault diagnosis with geometric control, switching to a controller without yaw control when the estimated effectiveness of any rotor drops below 50\%.
In this mode, the thrust of the faulty rotor pair is minimized while the remaining active rotor pair generates thrust to balance gravity, with yaw rotation passively constrained by rotational drag~\cite{yeom2024experimental}.
The position root mean square error (RMSE) is shown in Table~\ref{tb:rmse_comparison}.
W/O FD resulted in an altitude drop of approximately $27\mathrm{\,cm}$ during $t=10\text{--}15\mathrm{\,s}$, leading to a crash at $t=16.31\mathrm{\,s}$.
For W/O DES, the circular trajectory was tracked, and the translational RMSE was comparable to that of the proposed method. However, W/O DES produced an unnecessary yaw angular velocity during $t=10\text{--}15\mathrm{\,s}$, with its magnitude reaching a peak of $2.41\mathrm{\,rad/s}$.
In contrast, the proposed method successfully tracked the reference trajectory while keeping the yaw angular velocity within the constraints.
The proposed method also prevented unnecessary yaw rotation, with an RMSE for the yaw angle $\psi$ of $8.71\,\mathrm{deg}$ under minor faults compared with $54.98\,\mathrm{deg}$ for W/O DES.
In the scheme of Yeom et al.~\cite{yeom2024experimental}, the controller operated without switching during the single-rotor fault period ($5\mathrm{\,s} \le t < 10\mathrm{\,s}$).
However, at $t=10.44\mathrm{\,s}$, the estimated effectiveness of rotor~3 dropped below 50\%, triggering a switch to the controller without yaw control.
Following this transition, large yaw rotation occurred, with the magnitude of the yaw angular velocity reaching $12.15\mathrm{\,rad/s}$ and violating the angular velocity constraint $\omega_{\max} = 4.36\mathrm{\,rad/s}$.
Furthermore, after the severe fault at $t=15\mathrm{\,s}$, the active rotors were unable to maintain vertical force equilibrium, resulting in a crash at $t=15.68\mathrm{\,s}$.
%%%%%%%%%%%%%%%%%%%%%%%%%%%%%%%%%%
%%%RMSEの比較表
\begin{table}[tb]
  \caption{Position tracking RMSE along the $x$, $y$, and $z$ axes and 3D position RMSE throughout the simulation ($t = 0\text{--}25\,\mathrm{s}$) for the different controllers. Note that for W/O FD and Yeom et al.~\cite{yeom2024experimental}, the RMSE is evaluated until the altitude drops below 0 m.}\label{tb:rmse_comparison}
  \begin{tabular*}{\tblwidth}{@{} LCCCC @{}}
    \toprule
    \multirow{2}{*}{Controller} & \multicolumn{4}{c}{RMSE}                                                                 \\
                             & $x\mathrm{\,(m)}$        & $y\mathrm{\,(m)}$ & $z\mathrm{\,(m)}$ & Total$\mathrm{\,(m)}$ \\
    \midrule
    W/ DES                   & $0.0224$                 & $0.0148$          & $0.0307$          & $0.0408$              \\
    W/O DES                  & $0.0063$                 & $0.0272$          & $0.0453$          & $0.0532$              \\
    W/O FD                   & $0.0935$                 & $0.0673$          & $0.2066$          & $0.2365$              \\
    Yeom et al.~\cite{yeom2024experimental} & $0.0671$  & $0.2178$          & $0.1502$          & $0.2730$              \\
    \bottomrule
  \end{tabular*}
\end{table}
%%%%%%%%%%%%%%%%%%%%%%%%%%%%%%%%%
%%%%%%%%%%%%%%%%%%%%%%%%%%%%%%%%%%
%%%参照値をホバリングにしたときと，ペナルティ項を削除したシミュレーション結果の図
% \begin{figure}[pos=tb]
%   \centering
%   \includegraphics[width=0.53\linewidth]{image_simulation/quadrotor_fdft_clover_DES_Aero_DES_w3_en}
%   \caption[Comparison of yaw angular velocity under single and two-rotor faults.]{Comparison of yaw angular velocity, demonstrating the superiority of the proposed method in minimizing rotation during single and two-rotor faults. The fault scenario is identical to that in Fig.~\ref{fig:simulation}.}
%   \label{fig:simulation_compare}
%   \vspace{-2mm}
% \end{figure}
%%%%%%%%%%%%%%%%%%%%%%%%%%%%%%%%%%
%%%%%%%%%%%%%%%%%%%%%%%%%%%%%%%%%%
%%% Fault-diagnosis results in simulation
\begin{figure*}[tb]
  \centering
  \includegraphics[width=\linewidth]{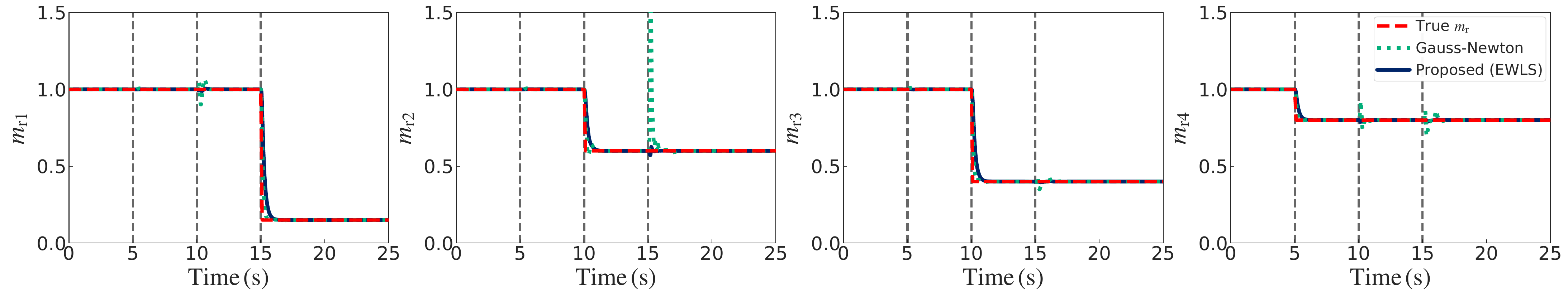}
  \caption{Time histories of the estimated rotor effectiveness under the proposed method and the Gauss-Newton method in the simulation.
  The vertical dashed lines indicate the fault initiation times
  $t=5,\,10,\,15\,\mathrm{s}$.}
  \label{fig:fault_diagnosis_sim}
\end{figure*}
%%%%%%%%%%%%%%%%%%%%%%%%%%%%%%%%%%

The proposed method also achieves fast and accurate fault diagnosis. As shown in Fig.~\ref{fig:fault_diagnosis_sim}, the estimated rotor effectiveness accurately tracks the actual changes, and the mean absolute error for each rotor was below $0.008$ throughout the entire period.
The RMSE averaged over the four rotors was $0.0342$ for the proposed EWLS method and $0.0377$ for the Gauss-Newton method used in our previous study~\cite{Muroki2025FaultTolerantControl}.
In addition, it suppressed large transient estimation errors immediately after the faults.

In addition to thrust losses, physical propeller damage changes the aerodynamic relationship between rotor thrust and reaction torque~\cite{Mao2024Propeller}, causing deviations in the coefficient $\kappa$.
To evaluate this effect, simulations were performed across 21 different values of the reaction torque coefficient $\kappa$ for rotor~1. Without updating the controller or fault diagnosis, $\kappa$ after the severe fault was set from $0\%$ to $200\%$ of its nominal value in $10\%$ increments. As in the nominal case, the quadcopter maintained stable flight without crashing, with the maximum 3D position RMSE across all values of $\kappa$ remaining below $0.08\,\mathrm{m}$.
When $\kappa$ was increased, the required equilibrium yaw angular velocity decreased, and the quadcopter satisfied the angular velocity constraint $\omega_{\max}$ in all cases.
When $\kappa$ was decreased, the yaw angular velocity exceeded $\omega_{\max}$ inherently because no feasible DES satisfying the constraint physically existed.
These results demonstrate that the proposed method maintains stable position tracking even under large variations in the reaction torque coefficient.

The above simulation results demonstrate that the proposed method maintains stable flight using a single fixed set of weights for both minor and severe faults.
Unlike the scheme of Yeom et al.~\cite{yeom2024experimental}, which resulted in a crash, the proposed method minimizes yaw angular velocity within the constraints.
%%%%%%%%%%%%%%%%%%%%%%%%%%%%%%%%%%%%%%%%%%%%%%%%%%%%%%%%%%%%%%%%%%%%%%%%%%%%%%%%
%%===========================================================================
\subsection{Hardware Experimental Setup}
\label{sec:real_exp_setup}
%%===========================================================================

\begin{figure*}[bt]
  \centering
  \includegraphics[width=0.7\linewidth]{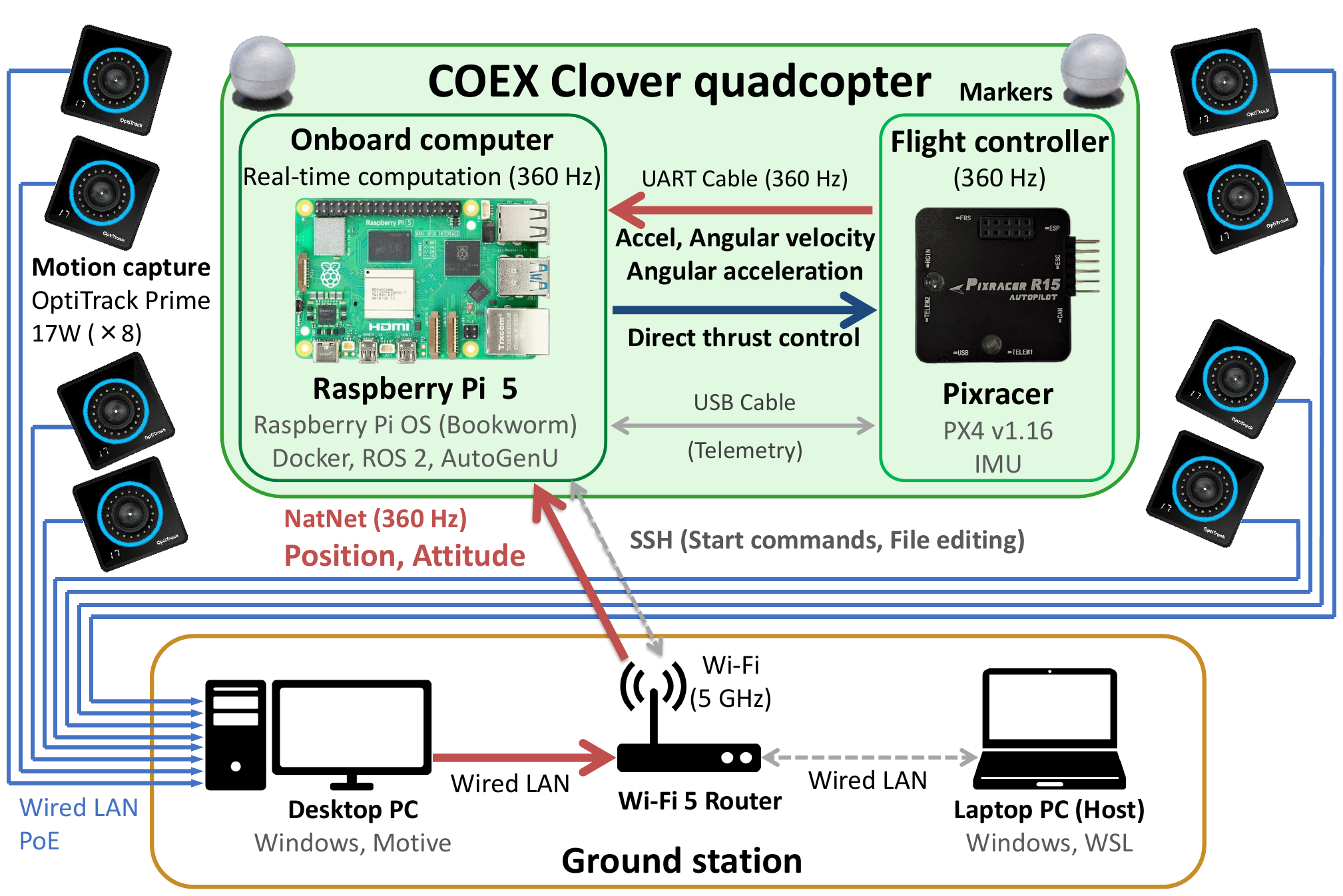}
  \caption{Hardware experimental environment, consisting of
    the customized Clover~4.2, a desktop PC for motion capture, a laptop PC for system monitoring,
    a Wi-Fi~5 router, and an OptiTrack motion capture system.}
  \label{fig:experiment_overview}
\end{figure*}

%%----------------------------------------------------------------------------
\subsubsection{System Configuration}
\label{sec:exp_sys}
%%----------------------------------------------------------------------------

As shown in Fig.~\ref{fig:experiment_overview}, the experimental system
consists of the customized Clover~4.2 quadcopter, two ground PCs, and a motion capture system.
On the quadcopter, the Pixracer flight controller ran PX4~v1.16 and communicated with the Raspberry~Pi~5 onboard computer.
Except for position and attitude measurements by the motion capture system, all control computations were performed onboard.
For safety, all flights were conducted within a $1.8 \times 1.8 \times 2.0\,\mathrm{m}$ area enclosed by netting.

An OptiTrack Prime~17W motion capture system~\cite{optitrack_prime17w_spec} with eight cameras was used to measure position and attitude.
The motion-capture data were then transmitted from the desktop PC to the Raspberry~Pi~5 via a Wi-Fi~5 router.
Velocity was estimated from the numerical derivative of the measured position.
Angular velocity, angular acceleration, and specific force were received from the Pixracer.
Each signal was low-pass filtered onboard to suppress sensor noise.
All sensor data were acquired and control commands were issued at $360\,\mathrm{Hz}$ ($\Delta t = 2.78\,\mathrm{ms}$).

%%----------------------------------------------------------------------------
\subsubsection{Parallel Computation Architecture}
\label{sec:exp_parallel}
%%----------------------------------------------------------------------------
The computation times of NMPC, DES optimization, and fault diagnosis are non-negligible compared to the control period.
To complete these computations within the control cycle, these modules are executed in parallel on dedicated CPU cores.
The remaining CPU core is reserved for operating system processes to reduce interference with the control computations.
Furthermore, the EWLS update in the fault diagnosis and the DES optimization are compiled using Numba~\cite{numba}, a just-in-time (JIT) compiler, to reduce their computational cost.
Since the DES optimization and NMPC use the fault diagnosis result from the previous control cycle, their references are based on information delayed by one or two control cycles.
In the event of a deadline miss, the controller uses the latest available DES references.
This delay is accounted for by the parameter setting described in Section~\ref{sec:exp_optuna} and the inherent robustness of NMPC.

%%----------------------------------------------------------------------------
\subsubsection{Weight Optimization for Hardware Experiments via Offline Simulation}
\label{sec:exp_optuna}
%%----------------------------------------------------------------------------
Parameters used in numerical simulations are not necessarily suitable for hardware experiments because of communication and processing delays, sensor noise, and model mismatch.
However, manual weight tuning on hardware is both time-consuming and potentially unsafe.
Thus, the cost-function weights, the final prediction horizon $T_{\mr{f}}$, and the C/GMRES stabilization parameter $\zeta$ for the hardware experiments were optimized via offline simulation using Optuna~\cite{akiba2019optuna}, a Bayesian hyperparameter optimization framework.
The simulations reproduced a 10-second, three-stage fault scenario that incorporated the sensor noise and communication delays observed in real flight.
The objective function was based on the sum of the tracking errors in the position and yaw angular velocity and the optimality error of the NMPC solver.
To reduce overfitting to a specific scenario, the objective function was evaluated across six tuning cases.
% To prevent the optimized weights from overfitting to a specific scenario, the
% objective function, based on the sum of the tracking errors in the position and yaw angular velocity, was evaluated across six test cases.
These cases were constructed by independently varying the communication
delays between $10$ and $25\,\mathrm{ms}$, the model error within $\pm 20\%$, and the time of fault
occurrence by $0$ to $+1.6\,\mathrm{s}$ from the nominal time.
The optimized weights listed in Table~\ref{tb:weight}, together with $T_{\mr{f}}=0.22\,\mathrm{s}$ and
$\zeta=164\,\mathrm{s^{-1}}$, were used directly in the hardware experiments without further adjustment.
The remaining parameters were the same as those listed in Tables~\ref{tb:parameter_nmpc} and \ref{tb:parameter_fd_des} for the simulation.

%%===========================================================================
\subsection{Hardware Validation of FTC}
\label{sec:real_exp_results}

We evaluated the proposed FTC framework through hardware experiments using the quadcopter described in
Section~\ref{sec:real_exp_setup}.
As in the simulation, the proposed method (W/ DES) was compared with W/O DES and W/O FD while losses of rotor effectiveness were introduced successively at three different times, and five flight trials were conducted for each control method.
Rotor-effectiveness losses were emulated in software by scaling the thrust command to each affected rotor.
This fault injection was implemented independently, and both the fault initiation times and the exact losses of effectiveness were unknown to the controller.

The three-stage fault scenario was as follows:
i) At $t=5\,\mathrm{s}$, the effectiveness of one rotor was reduced by 20\%.
ii) At $t=10\,\mathrm{s}$, the effectiveness of the rotor located diagonally opposite the first faulty rotor was reduced by 30\%, and that of one adjacent rotor was reduced by 50\%.
iii) At $t=15\,\mathrm{s}$, the effectiveness of the remaining rotor was reduced by 82\%.
The DES optimization showed that the faults introduced before $t=15\,\mathrm{s}$ were minor, requiring no yaw rotation, whereas the subsequent fault after $t=15\,\mathrm{s}$ was severe, requiring yaw rotation.
The reference position was set to a fixed hover point at an altitude of $1.0\,\mathrm{m}$ from $t=0$ to $25\,\mathrm{s}$.
To evaluate trajectory tracking under the severe fault, the reference was changed at $t=25\,\mathrm{s}$ to a horizontal circular trajectory with a radius of $0.25\,\mathrm{m}$ and a period of $4\,\mathrm{s}$.

%%%%%%%%%%%%%%%%%%%%%%%%%%%%%%%%%%
%%%実機実験結果の図
\begin{figure*}[tb]
  \centering
  \includegraphics[width=1.0\linewidth]{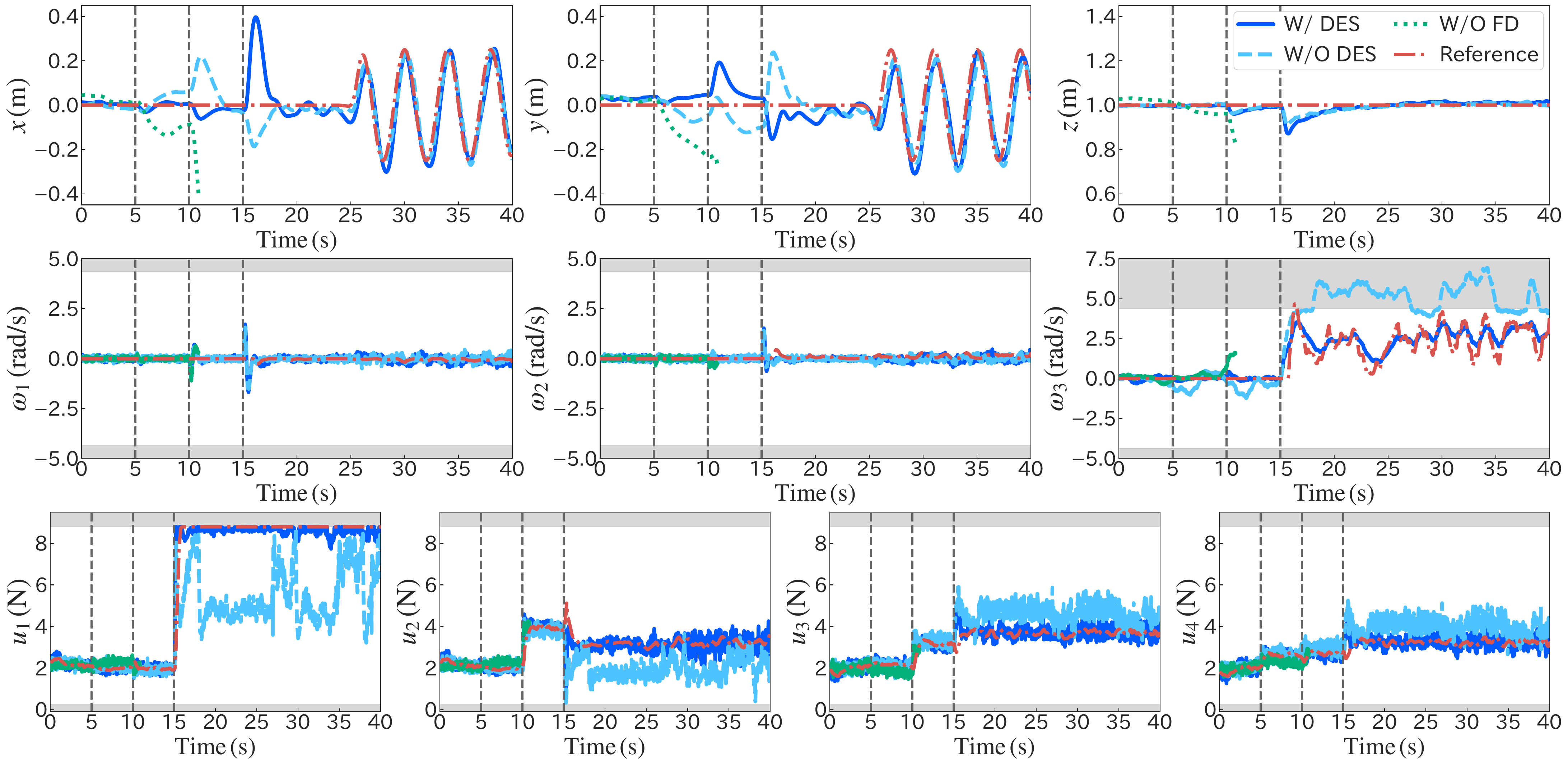}
  \caption{Representative time histories of position, angular velocity, and
control inputs in the hardware experiments.
        A 20\% effectiveness loss is introduced in one rotor at $t=5 \mathrm{\,s}$, followed by a 30\% loss in the opposing rotor and a 50\% loss in one adjacent rotor at $t=10 \mathrm{\,s}$, and an 82\% loss in the remaining rotor at $t=15 \mathrm{\,s}$.
    The W/O FD time history is shown only until the automatic emergency stop, which was activated to prevent a collision with the surrounding safety net.
    The reference values of $\boldsymbol{\omega}$ and $\boldsymbol{u}$ are provided by the DES for the proposed method.}
  \label{fig:exp_3}
\end{figure*}
%%%%%%%%%%%%%%%%%%%%%%%%%%%%%%%%%%
%%%%%%%%%%%%%%%%%%%%%%%%%%%%%%%%%%
% 誤差のまとめ
\begin{table}[bt]
  \caption{Position-tracking performance over five hardware flight trials. Values are reported as medians [minimum--maximum] across the five trials.}\label{tb:exp_position_statistics}
  \footnotesize
  \begin{tabular*}{\tblwidth}{@{} LCCC @{}}
    \toprule
    Controller
    & \makecell{3D position\\RMSE$\mathrm{\,(m)}$}
    & \makecell{Maximum\\3D error$\mathrm{\,(m)}$}
    & \makecell{Completed\\trials} \\
    \midrule
    W/ DES
    & $0.109\ [0.106\text{--}0.125]$
    & $0.433\ [0.419\text{--}0.462]$
    & $5/5$ \\
    W/O DES
    & $0.101\ [0.094\text{--}0.116]$
    & $0.310\ [0.275\text{--}0.364]$
    & $5/5$ \\
    W/O FD
    & N/A*
    & N/A*
    & $0/5$ \\
    \bottomrule
  \end{tabular*}

  \vspace{4pt}
  {\scriptsize{*None of the five W/O FD trials completed the evaluation period.}}
\end{table}
%%%%%%%%%%%%%%%%%%%%%%%%%%%%%%%%%%
%yawのまとめ
\begin{table}[bt]
  \caption{Magnitude of the yaw angular velocity after the severe fault over five hardware flight trials. Values are medians [minimum--maximum] over five trials.}\label{tb:exp_yaw_statistics}
  \footnotesize
  \begin{tabular*}{\tblwidth}{@{} LCCC @{}}
    \toprule
    Controller
    & \makecell{Mean $|\omega_3|$\\$\mathrm{(rad/s)}$}
    & \makecell{Peak $|\omega_3|$\\$\mathrm{(rad/s)}$}
    & \makecell{Constraints\\satisfied} \\
    \midrule
    W/ DES
    & $2.553\ [2.495\text{--}2.621]$
    & $3.887\ [3.540\text{--}4.086]$
    & $5/5$ \\
    W/O DES
    & $5.005\ [4.352\text{--}6.714]$
    & $7.151\ [6.943\text{--}8.140]$
    & $0/5$\\
    \bottomrule
  \end{tabular*}

  \vspace{4pt}
  {\scriptsize{W/O FD was excluded because all trials were stopped before the severe fault occurred.}}
\end{table}
%%%%%%%%%%%%%%%%%%%%%%%%%%%%%%%%%%
Figure~\ref{fig:exp_3} shows, for each control method, the time histories from the trial with the median 3D position RMSE among the five trials, where the RMSE for W/O FD is evaluated until the automatic emergency stop. The corresponding position-tracking performance is summarized in Table~\ref{tb:exp_position_statistics}.
The mean and peak magnitudes of the yaw angular velocity after the severe fault are summarized in Table~\ref{tb:exp_yaw_statistics}.
A video demonstrating the hardware flight experiments is provided in the supplementary material.

W/ DES successfully completed all five trials and maintained position tracking during both the minor-fault and severe-fault periods. During the minor-fault period, the magnitude of the yaw angular velocity remained close to zero except for the transient responses immediately after the
faults. The median RMSE for the yaw angle $\psi$ during this period was $7.18\,\mathrm{deg}$ [$5.13\text{--}10.06\,\mathrm{deg}$] across the five trials. After the severe fault at $t=15\,\mathrm{s}$, the DES optimization provided a nonzero reference for the yaw angular velocity, and the measured yaw angular velocity tracked this reference. All angular velocity constraints were satisfied in all five W/ DES trials.
Across the five W/ DES trials, the maximum transient altitude drop after the severe fault was $0.129\,\mathrm{m}$. The quadcopter quickly recovered its altitude in all trials, and this transient altitude drop remained sufficiently small for continued safe flight.
% W/ DES also tracked the circular reference trajectory from
% $t=20\,\mathrm{s}$ to $t=30\,\mathrm{s}$.

W/O DES also completed all five trials and achieved a position RMSE comparable to that of W/ DES.
However, even during the minor-fault period, W/O DES generated unnecessary yaw rotation, with the magnitude of the yaw angular velocity reaching up to
$3.061\,\mathrm{rad/s}$ across the five trials. After the severe fault, it produced substantially larger values of $|\omega_3|$, violating the angular velocity constraints in all five trials.
Thus, the DES optimization reduced unnecessary yaw rotation while maintaining comparable position RMSE.
% The penalty term is considered to have prevented the constraint from being violated.
In all five W/O FD trials, the quadcopter lost position tracking after the second-stage fault at $t=10\,\mathrm{s}$ and was automatically stopped at $t=10.87$--$11.49\,\mathrm{s}$ to prevent a collision with the safety net.
This result demonstrates that online fault diagnosis was necessary for continued flight under large losses of rotor effectiveness.

%%%%%%%%%%%%%%%%%%%%%%%%%%%%%%%%%%
%%% Fault-diagnosis results in hardware experiment
\begin{figure*}[tb]
  \centering
  \includegraphics[width=1.0\linewidth]{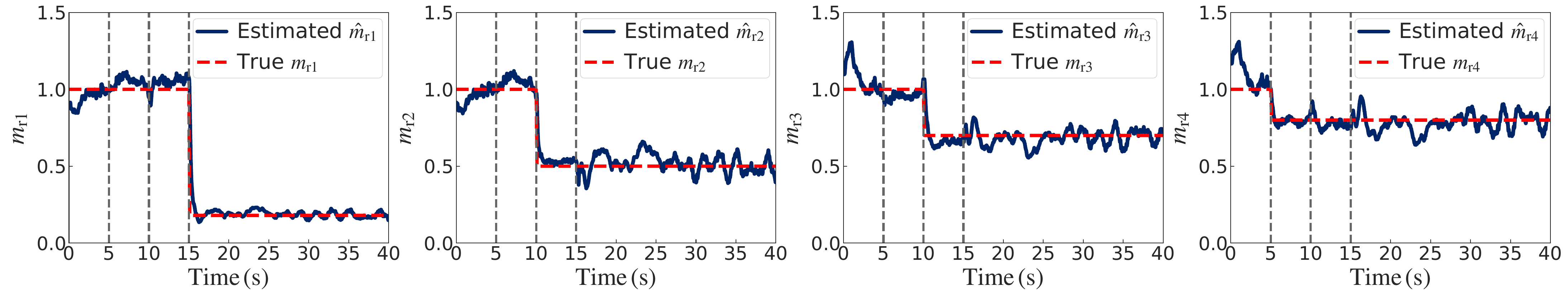}
  \caption{Time histories of the estimated rotor effectiveness $\hat{m}_{\mr{r}i}$ for $i=1,\dots,4$ in the hardware experiment, corresponding to the representative W/ DES flight trial shown in Fig.~\ref{fig:exp_3}. The vertical dashed lines indicate the fault initiation times $t=5,\, 10,\, 15\mathrm{\,s}$.}
  \label{fig:fault_diagnosis_exp}
\end{figure*}
%%%%%%%%%%%%%%%%%%%%%%%%%%%%%%%%%%
To evaluate fault diagnosis on real hardware, we show the estimated rotor effectiveness $\hat{m}_{\mr{r}i}$ in Fig.~\ref{fig:fault_diagnosis_exp}, corresponding to the representative W/ DES trial shown in Fig.~\ref{fig:exp_3}.
The EWLS estimator tracked the effectiveness losses with minimal delay at $t = 5$, $10$, and $15\mathrm{\,s}$, even during continuous yaw rotation and steady circular trajectory tracking.
Across all five trials, the median of the mean absolute error between the estimated and injected rotor effectiveness across four rotors was $0.0461\ [0.0388\text{--}0.0477]$, demonstrating consistent estimation performance.
The remaining estimation errors are considered to be caused by aerodynamic effects, IMU noise, and communication delays on physical hardware.

Table~\ref{tb:computation_time} summarizes the computation times of the three modules measured during the five hardware trials.
The mean computation time of each module was shorter than the $2.78\,\mathrm{ms}$ control period.
Although the DES computation time occasionally exceeded the control period, the deadline miss ratio was only $0.082\%$.
These rare deadline misses did not interrupt flight because the controller continued to use the latest available DES references.
\begin{table}[tb]
  \caption{Computation times measured over five hardware flight trials using the proposed method.}\label{tb:computation_time}
  \begin{tabular*}{\tblwidth}{@{} LCCC @{}}
    \toprule
    Module
    & \makecell{Mean\\time $\mathrm{(ms)}$}
    & \makecell{Maximum\\time $\mathrm{(ms)}$}
    & \makecell{Deadline miss\\ratio $\mathrm{(\%)}$} \\
    \midrule
    NMPC (C/GMRES)
    & $0.642$
    & $1.368$
    & $0.000$ \\
    Fault diagnosis (EWLS)
    & $0.162$
    & $0.357$
    & $0.000$ \\
    DES optimization (SLSQP)
    & $1.367$
    & $3.431$
    & $0.082$ \\
    \bottomrule
  \end{tabular*}
\end{table}

%%%%%%%%%%%%%%%%%%%%%%%%%%%%%%%%%%%%%%%%%%%%%%%%%%%%%%%%%%%%%%%%%%%%%%%%%%%%%%%%
\section{Conclusions and Future Work} \label{sec:conclusion}
This study proposed a fault-tolerant control framework that integrates online fault diagnosis using EWLS, DES optimization, and NMPC. The DES optimization determines whether an equilibrium state exists for maintaining altitude under the thrust constraints and computes references that minimize the magnitude of the yaw angular velocity at each control cycle.
Incorporating the estimated rotor effectiveness and the DES references into NMPC enables the controller weights to be set to constants independent of the fault state and allows a single controller to handle partial losses of effectiveness, severe rotor faults, and simultaneous multiple-rotor faults without fault-dependent controller switching or model linearization.

The proposed framework maintains yaw tracking under fault-free and minor fault conditions, while allowing the minimum yaw rotation required to maintain altitude by following the references computed by the DES optimization under severe faults.
Furthermore, the soft penalty term penalizes violations of the angular velocity constraints, enabling the controller to maintain position tracking while following the references derived from the DES optimization.

Feasibility analysis based on the DES optimization identified the range of rotor effectiveness values for which flight can be maintained subject to thrust and angular velocity constraints. Furthermore, the analysis clarified that increasing the rotational drag expands the region satisfying the angular velocity constraint by reducing the yaw angular velocity.
Numerical simulations and five hardware trials for each control method were conducted under fault conditions in which losses of rotor effectiveness were introduced successively into all four rotors.
In both evaluations, the proposed method maintained position tracking under both the minor faults and the severe fault.
Furthermore, the yaw angular velocity tracked the reference computed by the DES optimization.
The comparisons with and without DES references showed that DES optimization reduced unnecessary yaw rotation and prevented angular velocity constraint violations while maintaining comparable position RMSE.
The comparisons with and without fault diagnosis showed that online fault diagnosis was necessary for maintaining position tracking under the tested fault conditions.
The consistency between the simulation and hardware experiment results indicates that the proposed method is robust to model uncertainties and sensor noise present in the experimental setup.
The mean computation times of NMPC, DES optimization, and fault diagnosis were all shorter than the control period in the hardware experiments.
This confirms the real-time feasibility of the proposed method for practical applications.

Several practical limitations of the proposed framework indicate directions for future research.
First, the proposed framework cannot handle fault conditions where no feasible DES is found or the resulting angular velocity exceeds the prescribed bounds.
Therefore, an emergency landing control method should be developed to achieve a controlled descent under these severe fault conditions.
Second, the current experimental validation was restricted to an indoor motion-capture environment with software-based fault injection.
Future work should validate the framework using onboard position estimation based on visual-inertial odometry or a global positioning system, and evaluate its robustness under disturbances such as wind.
Furthermore, physical experiments involving propeller damage and motor degradation are required to examine real changes in rotor balance and aerodynamic characteristics.
Finally, implementing the proposed control framework on smaller quadcopters with resource-constrained onboard computers and flight controllers introduces computational challenges.
The computational cost of the fault diagnosis, DES optimization, and NMPC should be further reduced to facilitate online implementation on such smaller quadcopters.
% Future work will compare the proposed framework with other fault-tolerant
% control methods and develop safe landing control for cases in which no feasible DES exists.

%%%%%%%%%%%%%%%%%%%%%%%%%%%%%%%%%%%%%%%%%%%%%%%%%%%%%%%%%%%%%%%%%%%%%%%%%%%%%%%%
% CRediT authorship contribution statement
\printcredits

%%%%%%%%%%%%%%%%%%%%%%%%%%%%%%%%%%%%%%%%%%%%%%%%%%%%%%%%%%%%%%%%%%%%%%%%%%%%%%%%
% Declaration of generative AI and AI-assisted technologies in the manuscript preparation process
\section*{Declaration of generative AI and AI-assisted technologies in the manuscript preparation process}
During the preparation of this work, the authors used Google Gemini and OpenAI ChatGPT in order to proofread the manuscript, improve readability and language, and assist with writing and debugging code. After using these tools, the authors reviewed, edited, and verified the content and code as needed and take full responsibility for the content of the publication.

%%%%%%%%%%%%%%%%%%%%%%%%%%%%%%%%%%%%%%%%%%%%%%%%%%%%%%%%%%%%%%%%%%%%%%%%%%%%%%%%
% Declaration of competing interest
\section*{Declaration of competing interest}
The authors declare that they have no known competing financial interests or personal relationships that could have appeared to influence the work reported in this paper.

%%%%%%%%%%%%%%%%%%%%%%%%%%%%%%%%%%%%%%%%%%%%%%%%%%%%%%%%%%%%%%%%%%%%%%%%%%%%%%%%
% Acknowledgments
\section*{Acknowledgments}
This work was supported in part by JSPS KAKENHI Grant Numbers JP22H01510 and JP23K22780.

\appendix
\bibliographystyle{model1-num-names}
\bibliography{IEEEabrv,document}

\end{document}